\documentclass[sigconf,screen]{acmart}

\AtBeginDocument{%
  }

\usepackage{tabularx}
\usepackage{booktabs}
\usepackage[utf8]{inputenc}
\usepackage{textgreek}
\usepackage{tipa}
\usepackage{rotating}
\usepackage{array}
\usepackage{placeins}
\usepackage{xcolor}
\usepackage{balance}

\usepackage[normalem]{ulem}
\usepackage{xcolor}

\newcommand{\modified}[1]{\textcolor{black}{#1}} 
\copyrightyear{2027}
\acmYear{2027}
\setcopyright{cc}
\setcctype{by}
\acmConference[CHI '27]{Proceedings of the 2027 CHI Conference on Human Factors in Computing Systems}{May 10--14, 2027}{Pittsburgh, PA, USA}
\acmBooktitle{Proceedings of the 2027 CHI Conference on Human Factors in Computing Systems (CHI '27), May 10--14, 2027, Pittsburgh, PA, USA}
\acmDOI{10.1145/3856830.3876028}
\acmISBN{979-8-4007-3071-9/2027/05}

\begin{document}
\settopmatter{authorsperrow=3}

\title{SteMy: Designing Agentic AI to Support Biology Lab Workflows}

\author{Enson Zheng}
\affiliation{%
  \institution{University of Wisconsin--Madison}
  \city{Madison}
  \state{Wisconsin}
  \country{USA}
}
\email{ezheng25@wisc.edu}
\authornote{Corresponding author.}

\author{Yifei Qi}
\affiliation{%
  \institution{Columbia University}
  \city{New York}
  \state{New York}
  \country{USA}
}
\email{yq2469@columbia.edu}

\author{Winston La}
\affiliation{%
  \institution{University of Wisconsin--Madison}
  \city{Madison}
  \state{Wisconsin}
  \country{USA}
}
\email{wla2@wisc.edu}
\authornote{These authors contributed equally to this work.}

\author{Camryn Blum}
\affiliation{%
  \institution{University of Wisconsin--Madison}
  \city{Madison}
  \state{Wisconsin}
  \country{USA}
}
\email{cmblum2@wisc.edu}
\authornotemark[2]

\author{Olivia Jezior}
\affiliation{%
  \institution{University of Wisconsin--Madison}
  \city{Madison}
  \state{Wisconsin}
  \country{USA}
}
\email{ojezior@wisc.edu}
\authornotemark[2]

\author{Nasteha Sahal}
\affiliation{%
  \institution{University of Wisconsin--Madison}
  \city{Madison}
  \state{Wisconsin}
  \country{USA}
}
\email{nsahal@wisc.edu}
\authornotemark[2]

\author{Jade Elliott}
\affiliation{%
  \institution{University of Wisconsin--Madison}
  \city{Madison}
  \state{Wisconsin}
  \country{USA}
}
\email{jbelliott@wisc.edu}

\author{Xiaolin Liu}
\affiliation{%
  \institution{University of Wisconsin--Madison}
  \city{Madison}
  \state{Wisconsin}
  \country{USA}
}
\email{xliu2372@wisc.edu}

\author{Vivian Trach}
\affiliation{%
  \institution{University of Wisconsin--Madison}
  \city{Madison}
  \state{Wisconsin}
  \country{USA}
}
\email{trach@wisc.edu}

\author{Amy Koike}
\affiliation{%
  \institution{University of Wisconsin--Madison}
  \city{Madison}
  \state{Wisconsin}
  \country{USA}
}
\email{ekoike@wisc.edu}

\author{Jianhua Zhang}
\affiliation{%
  \institution{University of Wisconsin--Madison}
  \city{Madison}
  \state{Wisconsin}
  \country{USA}
}
\email{jz2@medicine.wisc.edu}

\author{Timothy J. Kamp}
\affiliation{%
  \institution{University of Wisconsin--Madison}
  \city{Madison}
  \state{Wisconsin}
  \country{USA}
}
\email{tjk@medicine.wisc.edu}

\author{Bilge Mutlu}
\affiliation{%
  \institution{University of Wisconsin--Madison}
  \city{Madison}
  \state{Wisconsin}
  \country{USA}
}
\email{bilge@cs.wisc.edu}

\renewcommand{\shortauthors}{Zheng et al.}

\begin{abstract}
 Agentic AI is increasingly capable of supporting scientific work, yet how such agents should fit the situated, longitudinal, and physically constrained nature of laboratory research remains unclear. Through 10 months of embedded observation and co-design with eight stem cell researchers, we identified challenges in experimental work and \modified{stakeholder expectations} for agentic support. These findings informed SteMy, an agent ecosystem distributing support across five roles spanning planning, execution, and analysis. Evaluating SteMy with 11 researchers revealed an asymmetry: during troubleshooting, it reduced time to identify errors from 2.6 to 0.7 minutes and reduced workload fourfold, with usability well above benchmark; during hands-on protocol execution, it eliminated missed-documentation errors but \modified{workload did not differ significantly} and usability was rated below benchmark. Researchers wanted assistance that adapts to task, expertise, and stage of experimentation while preserving scientific judgment and provenance. We contribute five design implications for agentic AI in scientific work.

\end{abstract}



\begin{teaserfigure}
\centering
 \includegraphics[width=0.9\textwidth]{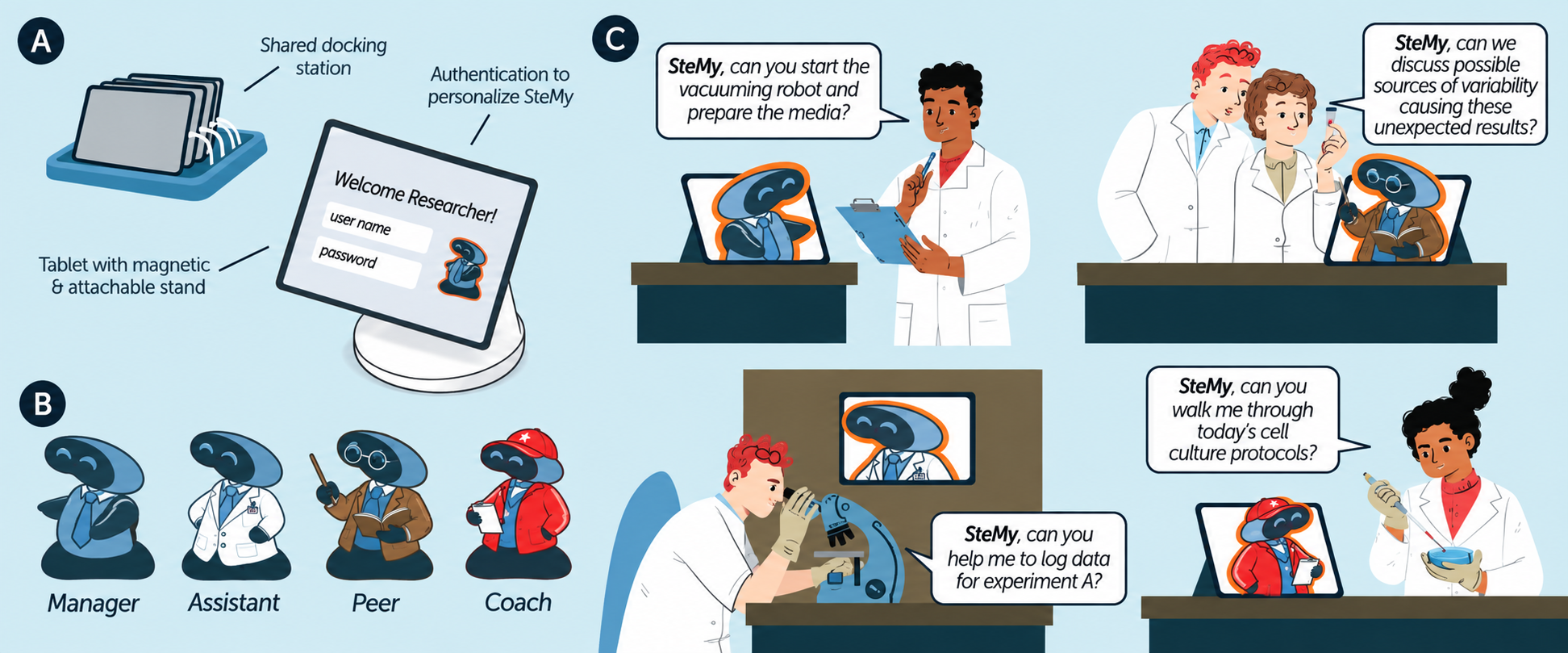}
  \caption{SteMy v2 across the stem cell research workflow.
  (A) Tablet-based embodiment with an attachable stand,
  shared docking station, and personalized login.
  (B) \textit{Manager}, \textit{Assistant}, \textit{Peer},
  and \textit{Coach} modes supporting research activities.
  (C) Example interactions with SteMy v2.}
\Description{Three-panel illustration of SteMy v2. A shows a tablet with a magnetic stand, shared docking station, and researcher login. B shows the Manager, Assistant, Peer, and Coach roles. C shows researchers asking SteMy to start media preparation, investigate unexpected results, log experimental data, and guide a cell culture protocol.}
  \label{fig:SteMyv2}
\end{teaserfigure}

\maketitle

\section{Introduction} 

Reproducibility is a persistent problem in preclinical biomedical research, and it is acute in stem cell work. \modified{Researchers use differentiation protocols to guide stem cells toward specialized cell types through timed interventions and controlled culture conditions \cite{Lian2013}. The resulting cells can be used to model disease, investigate underlying biological mechanisms, and screen potential therapies \cite{Lian2013,Volpato2020}.} In cardiac disease modeling, \citet{Maas2026} found that common measurements of human induced pluripotent stem cell (hiPSC) derived cardiomyocytes varied by more than 40\% across cell lines, with between-line variability in some cases exceeding the biological effect under investigation. Variability of this kind is not resolved by better protocols alone. A standardized protocol still has to be carried out by a researcher who monitors conditions, schedules time-sensitive steps, documents what actually happened, and decides how to respond when an experiment departs from the plan \cite{Volpato2020, Cheng2023}. Those decisions are made under practical constraints and are rarely recorded in full. Improving reproducibility therefore depends in part on supporting the people who translate protocols into practice, which makes it a problem for human-computer interaction (HCI) as well as for biology \cite{Feger2019}.

\modified{Stem cell research presents distinctive interaction challenges. Experiments unfold over weeks, involve time-sensitive and often irreversible procedures, and require tacit judgment that written protocols cannot fully capture. Researchers must also work within sterile environments where their hands and attention are occupied, limiting access to conventional interfaces. These constraints, shared with other forms of laboratory and fieldwork \cite{hou2026}, motivate studying how intelligent agents can support scientific practice.}

\modified{Recent scientific agents demonstrate capabilities spanning experimental planning, analysis, and physical laboratory guidance \cite{huang2025biomni, ghareeb2026multiagent, wang2025agenticlab}. However, technical capability does not establish how researchers want such systems integrated into their workflows, particularly given the longstanding gap between laboratory automation capabilities and adoption \cite{AutomationGap2020}.} \modified{Prior HCI research has identified the importance of accommodating tacit laboratory practices, reducing documentation burden, and supporting hands-on laboratory work \cite{Cambre2019, Feger2019, hou2026}. Yet how researchers want agentic AI designed and integrated across different stages of longitudinal experimentation remains insufficiently understood.}

In this paper, we report the design of SteMy, an AI agent for stem cell research developed together with the researchers who would use it. The work proceeded in three stages: 
\begin{itemize}
    \item a 10-month embedded field observation in a cardiovascular stem cell laboratory; 
    \item co-design sessions with eight researchers ranging from undergraduate research assistants to research scientists; 
    \item and a user study with 11 researchers using a working prototype during protocol execution and troubleshooting. 
\end{itemize}
Rather than beginning from a model of laboratory automation and asking whether researchers would accept it, we began from their accounts of how the work is done, and used the prototype to test whether the resulting design decisions held up in the laboratory.

The evaluation produced a sharper result than we expected. SteMy's value depended on what the researcher was doing with their hands. During troubleshooting, where researchers reason about a problem, it cut the time to identify an experimental error from 2.6 to 0.7 minutes, reduced workload more than fourfold, and was rated well above the usability benchmark. During protocol execution, where hands and eyes are committed to the bench, it eliminated missed-documentation errors but \modified{task duration and workload did not differ significantly}, total errors decreased but introduced new error types, and usability fell 27 points lower. \modified{The same system, built from the same design guidelines, provided substantial benefits during troubleshooting but introduced interaction trade-offs during hands-on execution.}

Our work makes three contributions: 
\begin{itemize}
    \item An account of how stem cell research is carried out in practice, drawn from 10 months of embedded observation and co-design with eight researchers, identifying three challenges that constrain the work and the opportunities for agent support they open.
    \item Motivated by these challenges, we derived five design guidelines from the co-design process spanning embodiment, functionality, interaction, trust, and personalization, which characterize how researchers want agents positioned across different stages of an experiment.
    \item SteMy, a system that instantiates those guidelines across five roles spanning planning, execution, and analysis, \modified{together with an evaluation with 11 researchers showing substantial benefits during troubleshooting and mixed outcomes during hands-on execution}. These findings were synthesized into five design implications for agentic AI in biological labs.
\end{itemize}

\section{Related Works}

\subsection{Intelligent Agents for Scientific Work}

Recent advances in large language models (LLMs) have enabled agentic AI in scientific work to increasingly broaden its capabilities across experiment design and scientific reasoning. \modified{Scientific agents can use prior results to design perturbation experiments \cite{roohani2025biodiscoveryagent}, combine biomedical tools and databases \cite{huang2025biomni}, and coordinate literature review, experiment planning, and analysis around experiments performed by scientists \cite{ghareeb2026multiagent}. In stem cell research, Wang et al.'s Agentic Lab shows how an agent can turn experimental plans into protocols, guide researchers at the bench, and help interpret results \cite{wang2025agenticlab}. Together, these studies show that agents can improve the selection of experimental candidates, answer biomedical database questions more accurately, and identify differences across organoid batches. As technical capabilities of these agents continue to grow, how researchers want to incorporate these capabilities into their existing lab routines remains an open design question.}

\modified{Prior HCI work has examined how researchers steer and verify AI assistance at specific points in scientific work. Cocoa improved steerability through co-planning and co-execution \cite{Feng2026}, while CoQuest found that processing delays gave researchers time to reflect and increased their perceived control during ideation \cite{Liu2024}. National lab employees reported using copilots for outputs they could readily check \cite{Wagman2025}, while O'Brien found unintended behavior in AI-generated scientific code \cite{OBrien2025}. These studies offer insights into AI use at specific points in scientific work, but leave open how researchers envision AI assistance fitting across stages of a wet-lab experiment.}

\modified{In multi-step AI workflows, intermediate outputs matter because they shape what happens next. Wu et al.'s AI Chains let users inspect and edit those outputs, Epperson et al.'s AGDebugger let users inspect and steer agent interactions, and Pareek et al. examined how visible cues such as agent disagreement and consensus shape judgments of trustworthiness \cite{Wu2022,Epperson2025,Pareek2026}. The roles that emerged from co-design with stem cell researchers illustrate how this concern extends across an experiment: records captured with AI assistance at the bench can inform researchers' decisions and what to investigate during troubleshooting.}

\modified{Details that matter for interpreting an experiment later can be difficult to capture at the bench. While designing the Vitro voice assistant, Cambre et al. found that cell-culture researchers relied on tacit knowledge to make decisions that written protocols left unspecified \cite{Cambre2019}. Feger et al. highlighted the need for research preservation tools to offer practical benefits to the scientists who contribute records \cite{Feger2019}, while Hou et al. found that physical constraints and reliance on tacit expertise can make AI difficult to use during hands-on work \cite{hou2026}. Together, these studies raise a question for longitudinal wet-lab work: how can agents adapt their guidance to the tacit knowledge researchers rely on at the bench while making the records they keep useful for later decisions, such as what to investigate when an experiment yields an unexpected result? We engaged stem cell researchers through co-design to understand their perspectives on where and how AI assistance could fit into their day-to-day work.}

\subsection{Reproducibility and Research Burden in Stem Cell Research}

\modified{Reproducibility of stem cell research is challenged by variability across donor selection, reprogramming approaches, culture media and techniques, differentiation protocols, resulting cell populations, and analysis \cite{Volpato2020}, particularly in disease models. Even optimized protocols require researchers to manage experimental variables whose effects may propagate across stages. Despite persistent challenges with experimental reproducibility and the availability of advanced automated systems, laboratory automation remains underutilized \cite{Burridge2011, SASAMATA2021, Biomolecular2011, Laboratory2018, Soldatova2006, Khaddor2023, Sparkes2010, AutomationGap2020}.}

\modified{Alternative to automation, prior HCI research has explored scientific record keeping through ButterflyNet \cite{Yeh2006} and hands-free protocol guidance and documentation through wearable interfaces \cite{Scholl2015}. These studies demonstrate opportunities to integrate documentation and procedural assistance into scientific workflows that may help reduce irreproducibility through improved documentation and guidance. These systems were developed for other settings, leaving open how their design approaches might translate to stem cell research.}

Failure to reproduce experiments also has consequences for researchers themselves. Biomedical research doctoral trainees have described failed replication as producing frustration, self-doubt, and uncertainty about their competence \cite{Lubega2023}, potentially compounding broader mental health challenges among researchers \cite{Evans2018, Pololi_Evans_Civian_Cooper_Gibbs_Ninteau_Dagher_Bloom-Feshbach_Brennan_2023}. Such findings highlight a human cost of irreproducibility beyond wasted time and resources: when experimental outcomes cannot be explained, researchers may internalize experimental uncertainty as personal failure. 

\modified{We treat researcher support and experimental reproducibility as complementary design objectives. We posit that the limited adoption of existing tools may stem from an incomplete understanding of what stakeholders expect from assistance, and that agentic AI could ease the burden of stem cell research while making reproducible practices easier to follow.}

\subsection{Human-Centered Design of Scientific Agentic AI}

\modified{A substantial body of work uses situated fieldwork and co-design to help identify requirements for interactive systems that may be overlooked by system designers, particularly in environments shaped by physical constraints and tacit practices \cite{Beyer1997,Zhang2023,Zhou2024,Klein2026,Stegner2022,Koike_2024,Koike2025,Wang2026LearnMate2,Pelikan2025,Hsu2023,Taylor2025,Taylor2024,Hu2024, Kim2026,Cedric2026,Yang2020,Yang2026}. The requirements surfaced through fieldwork and co-design can help determine what AI should contribute to an activity, from supplementing users' expertise \cite{Zhang2022} to helping researchers refine ideas through literature-grounded feedback \cite{Pu2025}.}

\begin{figure*}[t]
    \centering
\includegraphics[width=\textwidth]{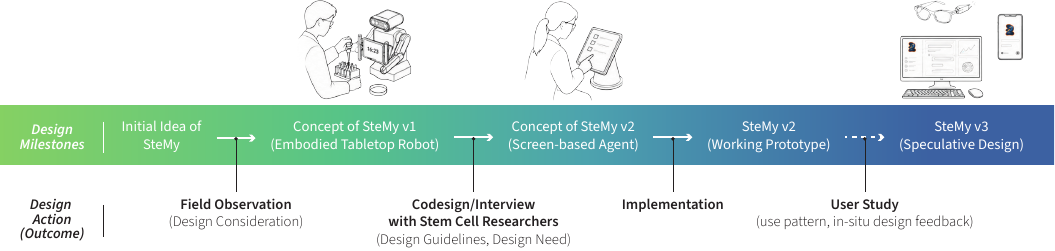}
\caption{\textbf{Design process of agentic AI to support biology lab workflow.} This figure illustrates the iterative evolution of the SteMy design project across three key phases. Field observations first informed SteMy v1, a tabletop social robotic research assistant. Participatory co-design with stem cell researchers then led to SteMy v2, shifting the concept to a portable, interactive, screen-based research workspace. Following implementation, a user study evaluated SteMy v2 and informed the speculative design of SteMy v3, which extends the system into a distributed agentic AI spanning devices, experimental activities, and collaborative scientific workflows.
}
\Description{Timeline of SteMy’s design process. Field observations produced design considerations for v1, an embodied tabletop robot. Co-design and interviews informed v2, a screen-based agent that was implemented as a working prototype. The user study of v2 informed v3, a proposed design spanning desktop, mobile, and wearable devices.}
\label{fig:SteMy-design-process}
\end{figure*}

\modified{Participatory design is particularly important for negotiating agent autonomy and interaction boundaries \cite{Muller1993,Sanders2008}. Prior human-AI interaction research emphasizes user control, correction, and appropriate reliance \cite{Bo2025}, alongside potential long-term consequences for professional expertise and judgment \cite{Ehsan2026}. Recent HCI research addresses related challenges through evidence provenance in PaperTrail \cite{MartinBoyle2026} and persistent representations of evolving workflows in ThinkFlow \cite{Chen2026}. For SteMy, these findings frame a central co-design question: which decisions do researchers want to retain, and what evidence or context would support those decisions? Accordingly, we used field observations to inform co-design with stem cell researchers, followed by an evaluation of prototype support for protocol execution and troubleshooting (Figure~\ref{fig:SteMy-design-process}).}

\section{Design Process} 
\modified{Our design process combined exploratory field observations followed by participatory co-design with stem cell researchers. Field observations informed SteMy v1, an initial concept subsequently critiqued and redesigned through co-design to produce SteMy v2 (Figure~2). All study procedures were reviewed and approved by a university Institutional Review Board (IRB).}

\subsection{Research Context} 
We conducted our investigation at an urban, public, university-affiliated cardiovascular research center in the Midwestern United States, hereafter referred to as the ``stem cell laboratory'' to protect participant confidentiality. The center houses multiple laboratories studying pluripotent stem cell-derived cardiomyocytes for disease modeling, differentiation, regeneration, and therapeutic applications. We focused on researchers directly involved in hands-on stem cell work, including undergraduate and post-baccalaureate research assistants, graduate students, postdoctoral researchers, and research scientists.  

\subsection{Field Observations} 

\begin{figure*}[t]
    \centering\includegraphics[width=\textwidth]{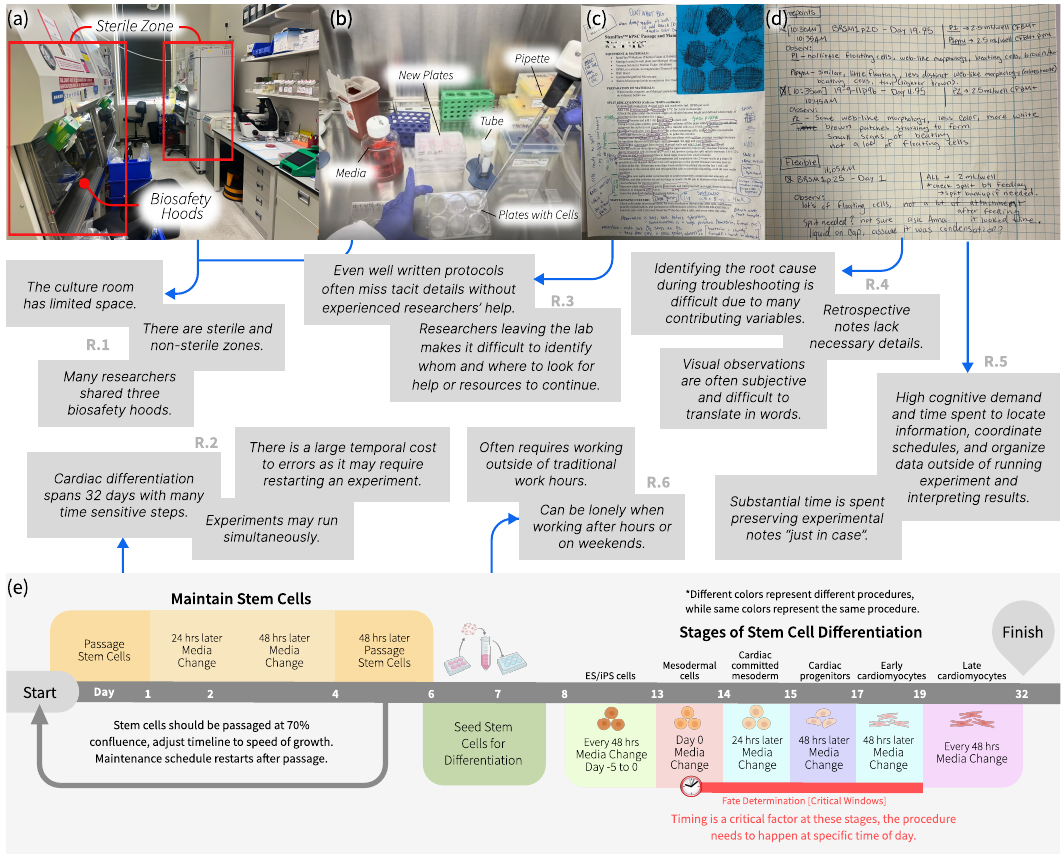}\caption{\modified{\textbf{Records that informed the derivation of initial design considerations from the exploratory field observations.}
    (a) Photos of the cell culture environment to illustrate spatial constraints and sterile and non-sterile zones.
    (b) Researcher's point of view during experimental procedures, with materials and equipment labeled within the biosafety hood.
    (c) Annotated stem cell protocol documenting tacit knowledge and procedural considerations.
    (d) Experimental notes documenting laboratory activities and contextual information.
    (e) Visualization of the stem cell maintenance and cardiac differentiation workflow, highlighting time-sensitive procedures and dependencies.
    The middle row illustrates records taken from field observations (R.1-R.6).}}
    \Description{Five panels link field observations to six records. A shows a crowded cell culture room with sterile zones marked around shared biosafety cabinets. B shows labeled materials and equipment from a researcher’s viewpoint inside a cabinet. C shows an annotated protocol, and D shows handwritten experimental notes. E traces a 32-day workflow from stem cell maintenance through cardiac differentiation, marking recurring media changes and time-critical steps. Callouts identify constraints involving space, timing, tacit knowledge, troubleshooting, administrative work, and working alone.}
    \label{fig:field-observation-artifacts}
\end{figure*}

\modified{We conducted a 10-month exploratory field observation in which the first author was embedded as a research assistant, participating in iPSC maintenance and cardiac differentiation \cite{Lian2013} experiments, which included cell culture maintenance, passaging stem cells, media changes, and time-sensitive differentiation protocols as illustrated in Figure \ref{fig:field-observation-artifacts}. The first author participated in approximately 10 experimental cycles, each lasting 32 days (Figure \ref{fig:field-observation-artifacts}(e)), although the exact number was not systematically recorded. Laboratory activities occurred daily, totaling at least 14 hours weekly, with observation frequency varying across weeks. While participating in stem cell experiments, the embedded author also observed other researchers' daily practices. Records included field notes, storyboard sketches, laboratory notebooks, and annotated protocols shown in Figure \ref{fig:field-observation-artifacts}.}

\begin{figure*}[t]
    \centering\includegraphics[width=\textwidth]{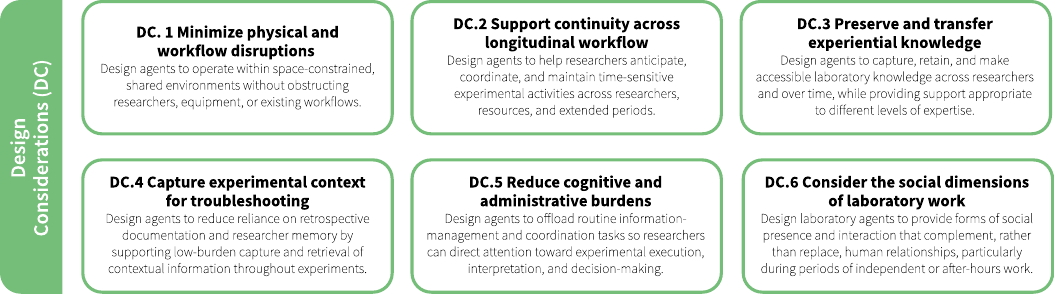}\caption{\modified{\textbf{Design considerations.}
    Records from the field observations (R.1--R.6) in Figure \ref{fig:field-observation-artifacts} were synthesized into six provisional design considerations (DC.1--DC.6), which informed the initial conceptualization of SteMy through early design.}}
    \Description{Six boxes summarize the initial design considerations. Minimize physical and workflow disruption, support continuity across experiments, preserve and transfer experiential knowledge, capture context for troubleshooting, reduce cognitive and administrative burdens, and consider the social dimensions of laboratory work.}
\label{fig:designconsideration}
\end{figure*}

\modified{The author team retrospectively discussed these field records amongst themselves and informally consulted a senior scientist to develop representative summaries (R.1-R.6), which derived the corresponding design considerations (DC.1--DC.6; as shown in Figure \ref{fig:designconsideration}). Because these were generated through author reflection and informal discussion with a stakeholder rather than formal participant elicitation, we treated them as provisional considerations for subsequent co-design rather than empirical study findings.}

\subsection{\textbf{SteMy v1: Initial Design Concept}} 
\modified{Informed by the field observations shown in Figure \ref{fig:field-observation-artifacts}, we developed SteMy v1 as a tabletop social robot for subsequent co-design (shown in Figure \ref{fig:SteMy-design-process}, with more detailed description in Supplementary Materials; see footnote \footnote{Supplemental materials are available at \url{https://osf.io/jucmv/overview}\label{note:supplemental materials}}). Its compact embodiment explored social presence during independent laboratory work (DC.6), informed by prior HRI research \cite{LEE2006,Ahmed2024,Fernando2022,Pereira2014,Ananto2021}, while avoiding the spatial demands of larger robotic systems (DC.1). Voice interaction supported hands-free assistance (DC.1), and a retractable screen enabled access to protocols and experimental information (DC.4). Proposed functions included research management and documentation (DC.2, DC.5), collaboration (DC.3), troubleshooting (DC.3, DC.4), and social interaction (DC.6).}

\modified{Because the exploratory observation was conducted in a single laboratory, the initial observations and design considerations were shaped by its local practices and workflows. Subsequent co-design with researchers from broader laboratory contexts helped explore these considerations beyond the initial setting.}

\modified{SteMy v1 served as a provisional design artifact rather than an optimal solution. Participants could modify or reject its embodiment, functions, and interaction modalities, including discarding the concept entirely. These materials supported co-design in order to promote reflection from stakeholders about their experiences, priorities, critiques, and envisioned forms of support, but were not included in the formal analysis.}

\subsection{Co-design Session}  

\subsubsection{\textbf{Co-design Materials}}
To guide the design process, we prepare context and concern cards grounded in R.1--R.6 (provided in Supplemental Materials  \modified{(section 1.2)}). These cards are designed to ground design activities in laboratory contexts identified during the field observation. Context cards were used to prompt participants to consider situations in which they might value SteMy's assistance, while concern cards were used to facilitate reflection on potential limitations, failure modes, and trade-offs. Additional materials included storyboard worksheets, a low-fidelity cardboard prototype of SteMy v1, and a video introducing SteMy v1 (Supplemental Materials). 

\subsubsection{\textbf{Participants}} Eight stem cell researchers (age 20–35, M=26.9, SD=5.2; 2 women, 6 men) from three labs participated in the co-design session. Participants ranged from undergraduate research assistants with \modified{about a} month of stem cell research experience to postdoctoral researchers with several years of experience (Table \ref{tab:co-design-demographics}). Participants were compensated \$25 USD/hour. 

\begin{table}[t]
\centering
\caption{\textbf{Co-design participant demographics. This table summarizes participant demographics. Columns report participant ID, role in the laboratory, length of experience working with stem cells, laboratory affiliation, and gender.}}
\resizebox{\columnwidth}{!}{%
\begin{tabular}{l c c c c}
\toprule
\textbf{ID} & \textbf{Role} & \textbf{Years Exp.} & \textbf{Lab} & \textbf{Gender}
\\
\midrule
P1 & Post-Doctoral Fellow & Several years & Lab A & M \\
P2 & Scientists (PhD) & Less than a month & Lab B & F \\
P3 & Post-Doctoral Fellow & Several years & Lab A & F \\
P4 & Graduate Student & Several years & Lab C & M \\
P5 & Undergraduate & About a month & Lab A & M \\
P6 & Research Intern (post-bachelor) & Several years & Lab A & M \\
P7 & Graduate Student & Several years & Lab A & M \\
P8 & Undergraduate & About a year & Lab A & M \\
\bottomrule
\end{tabular}%
}
\label{tab:co-design-demographics}
\end{table}

\subsubsection{\textbf{Procedure}} 
Below, we describe an overview of the co-design session activities. Each co-design session lasted 60 minutes. 

\begin{figure*}[!t]
    \centering \includegraphics[width=\linewidth]{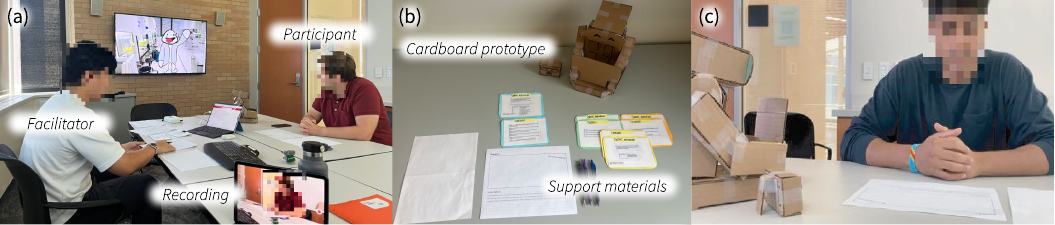}
    \caption{\textbf{Co-design session.}  (a): First author provided a brief introduction to the goals and SteMy v1 as a facilitator, after which participants began the co-design activity. (b) Worksheets, context and concern cards, plus a cardboard prototype of SteMy v1 were provided to support participants' design activity. (c) Semi-structured interviews with participants to understand their design preferences. \modified{To see the full SteMy v1 concept in detail visit supplemental materials.}}
    \Description{Three photographs show the co-design session. A shows a facilitator introducing SteMy v1 to a participant. B shows the materials used to redesign it, including worksheets, context and concern cards, and a cardboard prototype. C shows a participant in a follow-up interview about their design choices.}
    \label{fig:co-design-procedure}
\end{figure*}

\textbf{Part 1: Introductions (10 min).} Participants received a brief introduction to human-computer interaction (HCI) and human-robot interaction (HRI), the study goals and activities, preliminary observations the first author had in the field observation, and SteMy v1 through a short concept video. Because participants had limited prior experience in HCI or HRI, this introduction established a shared frame of reference. (Figure \ref{fig:co-design-procedure} (A))

\textbf{Part 2: Co-Design (40 min).} Participants were first asked to select a context card most relevant to their work, or define an alternative context, to ground their design exploration in a concrete context of use \cite{William2011,Carroll2000,Chin1997,Koike_2024}. Participants then had 20 minutes to independently redesign SteMy using storyboard worksheets, writing and drawing materials, and a low-fidelity cardboard prototype (Figure \ref{fig:co-design-procedure} (B)). They could modify or discard any aspect of SteMy v1. Participants who preferred not to draw could verbally describe their ideas for the facilitator to repeat, sketch and confirm. The facilitator provided no design input during this period. 

Participants subsequently presented their designs and rationale, with follow-up questions probing embodiment, functionality, interaction modalities, roles, and workflow integration. They were then presented with concern cards corresponding to their selected context and considered whether potential limitations or trade-offs would lead them to revise their designs. Participants could modify their design or justify retaining it; facilitator involvement remained limited to clarification and probing of participants' rationale. 

\textbf{Part 3: Semi-structured Interview (10 min).} Participants completed a semi-structured interview exploring how they envisioned SteMy integrating into their laboratory workflows and their broader perspectives on intelligent agents in stem cell research (Figure \ref{fig:co-design-procedure} (C)). Questions began broadly (e.g., ``Would you integrate SteMy into your laboratory? If so, how? If not, why?'') and follow-up probes were adapted to participants' responses. The full interview guide is provided in the Supplemental Materials. 

\subsubsection {\textbf{Data Analysis}}
All activities in co-design sessions were video-recorded with consent and transcribed for analysis. We analyzed co-design and interview transcripts using a multi-stage thematic analysis informed by \citet{braun2006}.

\textbf{Initial coding.} \modified{The first author open coded the complete dataset, while two additional analysts independently coded separate subsets comprising at least 30\% of participants each without access to the first author's coding (e.g., with eight participants, the first author analyzed all eight, while each additional analyst analyzed approximately three).} Coding followed a sequential deductive-inductive approach: transcripts were first examined using categories derived from the study aims and activities including physical embodiment, features and functions, and interaction modalities, and subsequently revisited to identify concepts not captured by these categories. 

\textbf{Collaborative interpretation and coding framework refinement.} Analysts compared coding in overlapping portions of the dataset and discussed conceptually similar codes and divergent interpretations. Disagreements were treated as opportunities to examine alternative readings of the data rather than solely as coding errors. Through this process, codes were added, removed, combined, separated, or redefined to produce a shared coding framework. When refinements substantively changed a code's interpretation or boundaries, the first author revisited relevant portions of the complete dataset. 

\begin{table*}[t!]
\centering
\caption{\modified{\textbf{Traceability of co-design
findings to qualitative codes and participant evidence.
Representative participant quotations and qualitative
codes illustrate the analytical relationships underlying
the three challenges (Ch1--Ch3) and five design guidelines
(DG.1--DG.5). These examples represent selected
relationships from the iterative qualitative analysis
rather than an exhaustive mapping of the coding framework.}}}
\footnotesize
\renewcommand{\arraystretch}{1.25}
\setlength{\tabcolsep}{5pt}

\begin{tabularx}{\textwidth}{
    >{\raggedright\arraybackslash}p{0.30\textwidth}
    >{\raggedright\arraybackslash}p{0.22\textwidth}
    >{\raggedright\arraybackslash}X
}
\toprule
\modified{\textbf{Challenge / Design Guideline}} &
\modified{\textbf{Representative Qualitative Codes}} &
\modified{\textbf{Representative Participant Quotes}} \\
\midrule

\modified{\textbf{Ch1:} Rigid workflows impose scheduling
and lifestyle constraints} &
\modified{Work-Life Balance; Media/Reagent Handling} &
\modified{``[Cell culture] doesn't take too much time, but
you can't necessarily do normal things you might
want to do [...] like if you want to do a weekend trip.''
(P2)} \\

\addlinespace[4pt]

\modified{\textbf{Ch2:} Low tolerance for error makes
prevention and troubleshooting critical} &
\modified{Experiment Tracking; Workflow Memory} &
\modified{``Did I feed it later? Did I forget to feed?
Did I take it out and look at it too long?''
(P6)} \\

\addlinespace[4pt]

\modified{\textbf{Ch3:} Routine work and training create
operational bottlenecks} &
\modified{Task Automation; Data Organization} &
\modified{``you're spending too much time organizing
the information [...] it's like dumb steps that
routinely happen to my life.'' (P3)} \\

\midrule

\modified{\textbf{DG.1:} Integrate into laboratory workflows
without adding physical or interaction burden} &
\modified{Verbal Feedback; Workflow Integration} &
\modified{``if I can hear it and just do it with my hands
[...] without taking my eyes off things, that could
be nice.'' (P2)} \\

\addlinespace[4pt]

\modified{\textbf{DG.2:} Support time-sensitive laboratory
work through management and procedural assistance} &
\modified{Media/Reagent Handling; Task Automation;
Data Organization} &
\modified{``I think the coolest thing it would be able
to do would be to actually change my media for me
on a Saturday.'' (P2)
\newline\newline
``if it can automatically generate those like folders [..] that routinely happens.'' (P3)} \\

\addlinespace[4pt]

\modified{\textbf{DG.3:} Capture experimental context
to provide in situ feedback and data-driven support} &
\modified{Experiment Tracking; Workflow Memory} &
\modified{``any information in the past, like what
I've done, would be helpful.'' (P6)} \\

\addlinespace[4pt]

\modified{\textbf{DG.4:} Preserve researcher oversight
through transparent and verifiable AI assistance} &
\modified{Collaborative Control; Evidence Grounding} &
\modified{``like interpreting the data or like finding
[...] the parameters [...] I might still [...]
prefer to [...] rely on myself first.'' (P3)
\newline\newline
``I always refer back to the paper that they cite
[...] I always ask them to provide the research
paper that it is citing from.'' (P6)} \\

\addlinespace[4pt]

\modified{\textbf{DG.5:} Personalize assistance to researcher
experience, responsibilities, and preferences} &
\modified{Protocol Training; Q\&A Interaction;
Personalized Guidance} &
\modified{``I don't [...] attempt protocol that I've
never seen before [...] they would see the protocol
before, so they have a general idea, and the robots
there to refine [...] or answer any [...] questions.''
(P5)
\newline\newline
``[SteMy] should be able to know you, know who it is
communicating with, so that it can personalize per
person.'' (P7)} \\

\bottomrule
\end{tabularx}

\label{tab:codes-challenges-guidelines}
\end{table*}

\textbf{Supplemental assessment of coding consistency.} Following collaborative development of the coding framework, all three analysts independently applied it to a shared subset comprising 30\% of the transcript data, constructed by randomly sampling sections from each participant’s transcript \modified{(e.g., 3.75\% from each of the eight participants' transcripts added up to 30\% of the dataset)}. If a sampled section overlapped with previously coded data, the analyst was asked to recode that section using the revised coding framework. Coding consistency was assessed using Krippendorff's $\alpha$, with $\alpha \geq .80$ as the criterion for sufficiently consistent application of the framework. When consistency fell below this criterion, analysts discussed areas of disagreement and refined the code definitions and boundaries. The revised framework was then independently applied to a newly and randomly sampled transcript using the same procedure, after which $\alpha$ was recalculated. This iterative process of refinement and assessment on new transcript data continued until the criterion was reached (final $\alpha = .821$; full statistics are provided in the Supplemental Materials). Reliability was used to assess the consistency with which analysts could apply the coding framework rather than to establish the validity or objectivity of the resulting qualitative themes. 

\textbf{Theme development. } \modified{Shared codes and associated excerpts were organized through affinity clustering by the first author to identify conceptual relationships, with preliminary groupings subsequently refined during theme development. Table~\ref{tab:codes-challenges-guidelines} illustrates this analytical synthesis through representative examples connecting participant quotations and qualitative codes to the three challenges (Ch1--Ch3) and five design guidelines (DG.1--DG.5).}

Candidate themes were reviewed collaboratively by the three analysts and broader author team against the coded excerpts and complete dataset, and iteratively refined to articulate their central organizing concepts. Themes were developed through interpretive significance rather than code frequency or inter-rater agreement. Final themes structure the qualitative findings in Preliminary Design Guidelines and Results; contributing codes are provided in the Supplemental Materials. 

\section{Preliminary Design Guidelines} 
\modified{We identified three challenges in stem cell research workflows and five preliminary design guidelines that informed SteMy v2.}

\subsection{Challenges in the Stem Cell Research Process}

\subsubsection{Challenge 1: Rigid workflows impose scheduling and lifestyle constraints (Ch1)}

\modified{Reinforcing R.2 from field observations, a participant described stem cell differentiation as a \textit{“flow process”} (P1), in which protocols can span several weeks and require tasks to be completed at strict time intervals.} Although individual tasks may not require substantial time, this rigidity constrains researchers’ schedules: \textit{“it doesn’t take too much time, but you can’t necessarily do normal things you might want to do”} (P2). \modified{This comment builds on R.2 into constraints stem cell research puts on participants' personal lives}. Participants consequently saw opportunities for SteMy to alleviate these constraints, including reducing the need to \textit{“come in on the weekend”} (P2)  \modified{strengthening DC.2}. 

\subsubsection{Challenge 2: Low tolerance for error makes prevention and troubleshooting critical (Ch2)}

The rigidity of stem cell research workflows is compounded by its low tolerance for error \modified{and sensitivity to minor perturbation}. Even small disruptions, such as \modified{running out of media}, can introduce \textit{“critical timing errors”} (P2), while researchers described difficulty determining which of many possible factors caused variability: \textit{“Did I feed it later? Did I forget to feed? Did I take it out and look at it too long?”} (P6). Remembering and tracking these variables was described as \textit{“really, really challenging”} (P1), yet a single mistake can compromise weeks of work. \modified{These reflections corroborate R.4 and support DC.4}.

\subsubsection{Challenge 3: Routine work and training create operational bottlenecks (Ch3)}

Participants above the undergraduate level frequently described routine laboratory work and training as operational burdens. \modified{Supporting R.5 and DC.5,} activities such as organizing data, documenting experiments, and adjusting equipment were described as \textit{“dumb steps that routinely happen”} (P3), while electronic note-taking was difficult to maintain consistently during experiments (P1). Participants wanted to \textit{“speed up routine work”} (P7) and reduce basic tasks that distract from higher-level research (P4). \modified{Building on R.3, senior researchers described recurring training demands caused by turnover, while less-experienced researchers sometimes felt ``just thrown into it'' (P5), revealing a tension between the training burden of experienced researchers and the support needs of newcomers.}

\subsection{Preliminary Design Guidelines for SteMy v2}

\modified{We synthesized participants' expectations into five preliminary design guidelines for SteMy v2.}

\subsubsection{Design Guideline 1: Integrate into laboratory workflows without adding physical or interaction burden (DG.1)} Participants prioritized functional, space-efficient designs over sociable embodiment. Human-like features were considered \textit{“fun but not necessary”} (P1), and participants emphasized that a physical body would provide little value unless SteMy performed physical tasks (P1, P4, P7). \modified{These expectations suggest that space-efficient design (DC.1) takes precedence over social companionship (DC.6).} Instead, participants envisioned SteMy as compact, integrated with existing laboratory equipment (P1–P4, P8), or positioned near researchers while they worked (P6, P7).

Participants all preferred hands-free interaction in sterile environments, \modified{strongly supporting DC.1} with P2 explaining, \textit{“if I can hear it and just do it with my hands...without taking my eyes off things, that could be nice.”} Visual displays were nevertheless consistently requested, and participants wanted SteMy to minimize unnecessary interruptions while remaining proactive when errors occurred (P2-3, P5, P6, P8). \modified{These findings extend DC.1 by identifying audio and visual interfaces as potential means of enabling hands-free interaction and offering initial insights into desired agent behaviors during assistance.}

\subsubsection{Design Guideline 2: Support time-sensitive laboratory work through management and procedural assistance (DG.2)} Participants consistently envisioned SteMy supporting laboratory management, particularly scheduling, protocol tracking, and inventory. They wanted the agent to understand experimental protocols and coordinate protocol-dependent tasks with researchers’ other commitments (P1–P3, P5, P6), including automatically scheduling experimental work around personal calendars. Participants also requested procedural assistance through documentation, data organization, protocol guidance, and real-time instructions (P1–P3, P6, P7). \modified{These findings strongly support DC.5 and DC.2, suggesting that participants desire to delegate experimental workflow management to the agent while better balancing their professional and personal lives.} 

\subsubsection{Design Guideline 3: Capture experimental context to provide in situ feedback and data-driven support (DG.3)} \modified{Strongly supporting DC.4,} participants wanted SteMy not only to assist with \modified{experimental management} but also to observe and interpret experimental progress. They envisioned the agent detecting issues such as overgrowth, spontaneous differentiation, and contamination—\textit{“things a [AI] can catch while a human cannot”} (P8)—and providing real-time alerts based on observations such as cell morphology. Participants additionally wanted SteMy to document experimental context, organize observations into parameters, visualize trends, and support retrospective troubleshooting (P1, P3, P6, P7). Some extended this concept beyond an individual experiment, envisioning access to scientific literature, comparisons with other laboratories, and even shared \textit{“database[s] of negative results”} (P2). \modified{These expectations extend DC.4 beyond experimental monitoring to agents that augment researchers' ability to capture, compare, and maintain awareness of experimental context.}

\subsubsection{Design Guideline 4: Preserve researcher oversight through transparent and verifiable AI assistance (DG.4)} \modified{A new expectation emerged addressing agent autonomy, } participants were cautious about relying on AI for scientific interpretation, preferring it for methodical tasks and information curation rather than independently generated scientific conclusions. Concerns about misinformation and bias further reinforced the need for human oversight. P3 wanted to be able to \textit{“check if it's wrong”} and preferred that SteMy confirm its interpretation before acting by asking, \textit{“Did I understand this right?”}. \modified{These findings reinforce prior HCI work on preserving higher-level scientific reasoning and ensuring verifiable AI assistance \cite{Feng2026, OBrien2025, Wagman2025}, extending our initial design considerations to agent autonomy.}

\subsubsection{Design Guideline 5: Personalize assistance to researcher experience, responsibilities, and preferences (DG.5)} Participants emphasized that SteMy’s functionality should not be applied uniformly across researchers. As P7 explained, \textit{“[SteMy] should be able to know you, know who it is communicating with, so that it can personalize per person,”} including allowing unwanted features to be turned off. Desired assistance also differed by experience level. Undergraduate researchers particularly valued coaching, feedback, and access to guidance when mentors were unavailable (P5), whereas more experienced researchers emphasized assistance with routine laboratory management (P1). \modified{These findings reinforce and extend DC.3 to the personalization of assistance types.}

\section{Development of \textit{SteMy v2}} 

\modified{Building on the co-design findings, we developed SteMy v2 to support researchers throughout the experimental lifecycle shown in Figure \ref{fig:SteMyv2}. Its features reflect DG.1--DG.5, with detailed interfaces and workflows illustrated in the Supplemental Materials due to space constraints.}

Motivated by DG.5, SteMy v2 distributes support across five complementary roles: \textit{Manager-SteMy} coordinates experimental work; \textit{Coach-SteMy} helps formalize experimental methods; \textit{Assistant-SteMy} provides situated support during experimental execution and documentation; \textit{Peer-SteMy} supports literature-grounded reasoning, data-driven troubleshooting, and reflection; and \textit{Dr. SteMy} supports data analysis, reproducibility assessment, and experimental optimization (Figure ~\ref{fig:SteMyv2_screen}; with more details in supplemental materials). \textit{Dr. SteMy} was initially conceptualized as part of \textit{Peer-SteMy} but was later separated into a distinct role to differentiate data-driven analysis and optimization from broader scientific reasoning and troubleshooting. \modified{However, future iterations could consolidate \textit{Peer-SteMy} and \textit{Dr. SteMy} into a single role.}

\modified{The five roles share a persistent study workspace containing protocols, execution records, observations, measurements, literature, and analyses.} \modified{Researchers retain responsibility for evaluating AI-generated recommendations and making experimental decisions (DG.4).}

\subsection{System Overview: Collaborative Support Across Experimental Stages}

\modified{SteMy organizes experimental work into three stages: Plan, where researchers develop executable protocols; Execute, where SteMy supports scheduling, procedural guidance, and documentation; and Analyze, where accumulated records support troubleshooting, reproducibility assessment, and optimization. A shared study workspace preserves experimental context and provenance across these stages (DG.3). Figure~\ref{fig:SteMyv2_screen} illustrates the workflow, with full system workflow provided in the Supplementary Materials.}

\begin{figure*}[!t]
    \centering
    \includegraphics[
        width=\textwidth,
        height=0.92\textheight,
        keepaspectratio
    ]{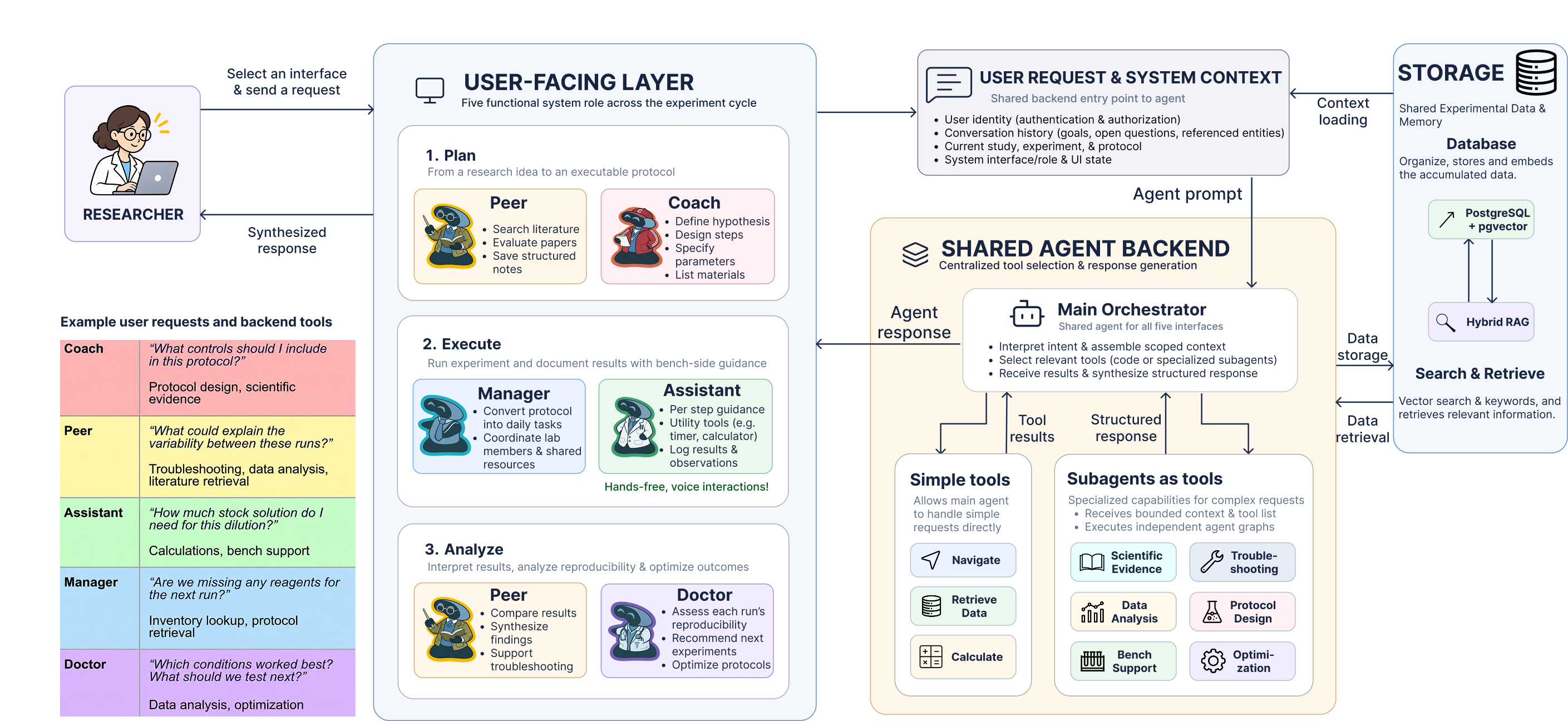}
\caption{\modified{\textbf{SteMy's agentic architecture and functional roles.}
Five user-facing roles (\textit{Coach}, \textit{Peer}, \textit{Manager}, \textit{Assistant}, and \textit{Dr. SteMy}) support experimental planning, execution, and analysis through a shared agent system. A central orchestrator processes user requests and contextual information, selecting direct backend tools or specialized subagents to execute tasks and synthesize responses. Shared experimental records and persistent conversation memory are stored in PostgreSQL, with pgvector supporting hybrid retrieval-augmented generation (RAG). Example requests illustrate how functional interfaces connect to shared backend capabilities.}}
\Description{Architecture diagram showing how researchers access a shared backend through five roles. \textit{Peer} and \textit{Coach} support planning, \textit{Manager} and \textit{Assistant} support execution, and \textit{Peer} and \textit{Dr. SteMy} support analysis. A central orchestrator uses the request and its context to select direct tools or specialized subagents and synthesize a response. Shared storage provides experimental records and conversation history for retrieval.}
    \label{fig:SteMyv2_screen}
\end{figure*}

\subsection{Situated and Multimodal Collaboration}

\begin{figure*}[!t]
    \centering
    \includegraphics[width=\textwidth]{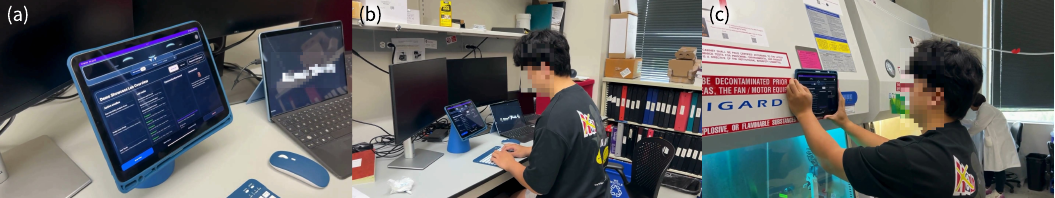}
    \caption{\textbf{Modality of SteMy v2.} 
    (a) SteMy v2's tablet-based interface and portable stand; 
    (b) Click and typed interaction during desk-based activities; and
    (c) magnetic to biosafety cabinet to support hands-free and situated interaction during hands-on experimental work. 
    }
    \Description{Three photographs show the portable SteMy tablet. A shows the tablet on its stand. B shows a researcher using the interface at a desk. C shows the tablet mounted beside a biosafety cabinet for access during hands-on work.}
    \label{fig:modality}
\end{figure*}

\modified{SteMy uses a portable tablet supporting graphical, typed, push-to-talk, and hands-free voice interaction (DG.1; Figure \ref{fig:modality}). Researchers can switch modalities across desk-based and laboratory activities while retaining the same study workspace.}

\subsubsection{Plan}

Researchers begin by creating or entering a \textit{study workspace}, which organizes the protocols, experimental records, collaborators, notes, literature, and analyses associated with a research project. Within a study, \textit{Peer-SteMy} and \textit{Coach-SteMy} support the transition from an initial research question to an executable experimental plan.

Reflecting DG.4's emphasis on verifiable AI assistance, \textit{Peer-SteMy} grounds exploratory scientific reasoning in source-linked literature. Researchers can query PubMed in natural language, inspect retrieved publications and their methods, and save relevant evidence to the active study rather than relying solely on generated responses. These materials form a study-specific knowledge base that can subsequently ground protocol development, troubleshooting, and scientific reflection.

Supporting participants' desire for procedural assistance (DG.2), \textit{Coach-SteMy} helps translate an experimental method into an executable protocol by identifying missing or ambiguous information and structuring procedures, materials, measurements, and tracked parameters. Consistent with DG.4, these outputs remain proposals: researchers review and revise the resulting protocol before approving it for execution. All features in this section are illustrated in Supplemental Materials.

\subsubsection{Execute}

To support the time-sensitive management needs identified in DG.2, \textit{Manager-SteMy} translates the approved protocol into a concrete experimental schedule containing ordered tasks, time-sensitive activities, and required materials. It identifies scheduling conflicts and potential material shortages before execution, supporting coordination of multi-day experimental workflows. 

During experimental execution, \textit{Assistant-SteMy} combines the procedural assistance envisioned in DG.2 with the in-situ context capture of DG.3. Based on the active protocol step, researchers can request guidance, perform common experimental utilities such as calculations and timers, navigate between steps, and record measurements, observations, and deviations. Recorded information is timestamped and associated with the corresponding experiment run and protocol step, preserving the context in which experimental observations and measurements were produced. \textit{Assistant-SteMy's} guidance interface is shown in Figure \ref{fig:stemy-evaluation-interfaces}(a).

To minimize interaction burden during physical and sterile work (DG.1), researchers can access these functions through push-to-talk, or hands-free voice interaction, allowing SteMy to remain accessible while researchers handle samples. Researchers nevertheless retain responsibility for physical execution and real-time experimental judgment (DG.4). 

\modified{SteMy saves completed procedures, measurements, observations, deviations, and material usage as an as-performed execution record, distinguishing actual execution from the intended protocol (DG.3).} All features in this section are illustrated in Supplemental Materials.

\subsubsection{Analyze}
\modified{The Analyze stage builds on the experimental context SteMy is intended to capture during execution and planning. \textit{Peer-SteMy} supports troubleshooting by comparing measurements, observations, execution conditions, and deviations across experimental runs (Figure \ref{fig:stemy-evaluation-interfaces}(b)). \textit{Dr. SteMy} uses accumulated records to assess reproducibility by comparing execution conditions before evaluating outcome consistency (DG.3).}
 
\modified{For optimization, \textit{Dr. SteMy} proposes candidate parameter combinations from eligible prior runs. Researchers define the tunable parameters, controls, and objectives, select conditions for evaluation, and determine whether to accept system-generated recommendations (DG.4). The system is designed to update its model using verified as-performed parameters from comparable runs (DG.3).} All features in this section are illustrated in Supplemental Materials.

\subsection{Technical Implementation} 

\modified{SteMy is implemented as a React/Vite web application with a FastAPI backend, PostgreSQL with pgvector for relational storage and vector-based retrieval, and LangChain/LangGraph for agent orchestration using gpt-5.4-mini via the OpenAI API. Figure~\ref{fig:SteMyv2_screen} illustrates the shared agent architecture and request-processing pipeline.}

\paragraph{Agent Architecture and Routing}

\modified{SteMy's five user-facing roles (\textit{Manager}, \textit{Coach}, \textit{Assistant}, \textit{Peer}, and \textit{Dr. SteMy}) are functional interfaces to a shared agent system rather than independent agents. Researchers select an interface based on their task, but all requests are processed by a central orchestrator. The selected role provides interaction context, while the orchestrator interprets user intent and dynamically selects relevant tools through semantic retrieval. Simple operations, including navigation, calculations, and data retrieval, are handled through direct backend tools. Complex requests are delegated to six specialized subagents: scientific evidence synthesis, protocol design, bench support, troubleshooting, data analysis, and optimization. Each subagent executes an independent agent graph with isolated, task-specific context and bounded capabilities, returning structured results that the orchestrator synthesizes into a response.}

\modified{Security and privacy are enforced through authenticated, study-scoped access controls. Agent-proposed modifications to experimental records, tasks, inventory, or measurements require explicit researcher confirmation and server-side authorization.}

\paragraph{Context and Information Sharing}

\modified{For each request, a context manager constructs the orchestrator's input from the active study, selected interface, recent conversation, and persistent memory of previous objectives, decisions, and referenced entities. The manager estimates token usage and selectively trims or compacts older dialogue to remain within the model's context budget. Additional information is retrieved through database queries and hybrid retrieval-augmented generation (RAG), combining keyword and vector similarity search using reciprocal rank fusion (RRF).}

\modified{Specialized subagents receive task-specific prompts and operate in isolated execution contexts rather than inheriting the orchestrator's working memory. They independently retrieve relevant study-scoped evidence through permitted tools. Because all roles access the same underlying experimental records, information collected through one interface can subsequently support requests through another.}

\modified{For example, a request to \textit{Manager-SteMy} for measurements from a previous experiment can be fulfilled through direct database retrieval. In contrast, a question about unexpectedly low cardiomyocyte yields can be delegated to the troubleshooting subagent, which examines relevant protocols, measurements, and supporting evidence before returning possible explanations to the orchestrator for synthesis and presentation.}

\section{User Studies} 
\modified{We evaluated SteMy v2's usability, perceived utility, task performance, workload, trust and opportunities for design refinement through an interactive user study and semi-structured interviews (Figure~\ref{fig:teaser}).} 

\begin{figure*}[!t]
    \centering
    \includegraphics[width=0.8\textwidth]{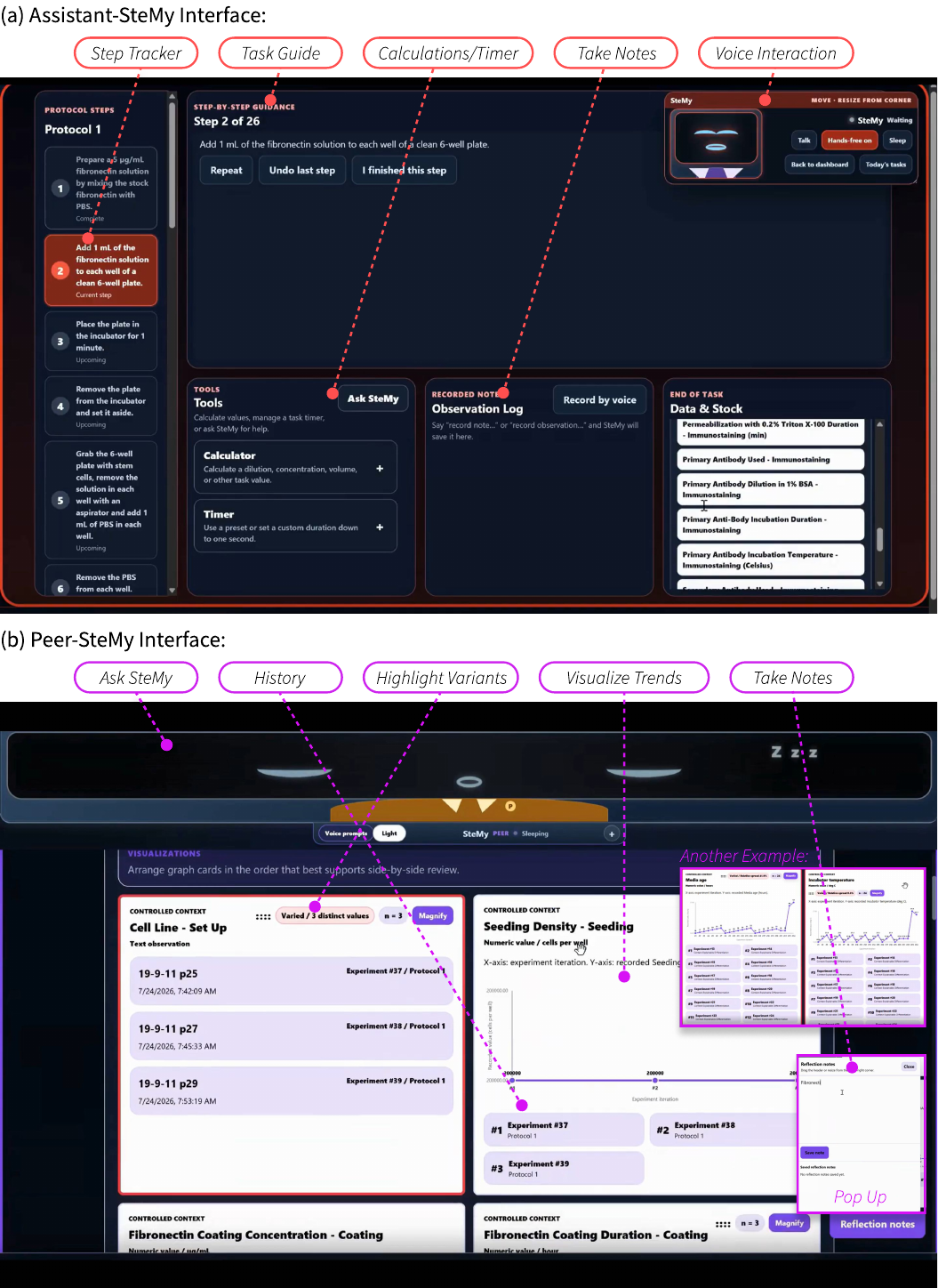}
    \caption{\modified{\textbf{Illustrative screenshots of SteMy interfaces used by participants during the user study.}
    (a) \textit{Assistant-SteMy} interface supporting protocol execution through step-by-step guidance, progress tracking, voice interaction, calculations, timers, and experimental documentation.
    (b) \textit{Peer-SteMy} interface supporting troubleshooting through visualization of experimental trends, highlighting variations in experimental conditions, access to historical records, reflection notes, and conversational assistance.
    Screenshots of interfaces describing the whole system workflow are available in the supplemental materials.}}
    \Description{Two annotated screenshots show the evaluated interfaces. A shows \textit{Assistant-SteMy} with a protocol step tracker, step-by-step guidance, a calculator and timer, an observation log, and voice controls. B shows \textit{Peer-SteMy} with a conversational assistant, historical records, highlighted differences across runs, trend plots, and a notes panel.}
    \label{fig:stemy-evaluation-interfaces}
\end{figure*}

\begin{figure*}[!t]
    \centering
    \includegraphics[
        width=\textwidth,
        height=0.75\textheight,
        keepaspectratio
    ]{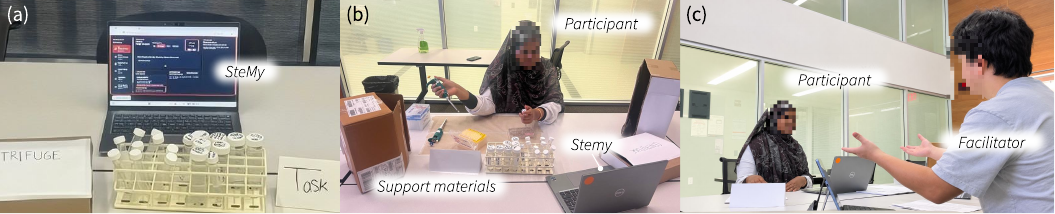}
    \caption{\textbf{User study session.}
    (a) Representation of the SteMy prototype used by participants.
    (b) Participant performing a laboratory protocol with SteMy's assistance.
    (c) Semi-structured interview eliciting participant feedback on their experience with SteMy.}
    \Description{\modified{Photographs of the user study setup, protocol execution, and participant interview.}}
    \Description{Three photographs show the user study. A shows the SteMy prototype beside laboratory supplies. B shows a participant performing a simulated protocol with SteMy and study materials. C shows the participant and facilitator in a semi-structured interview.}
    \label{fig:teaser}
\end{figure*}

\modified{We interactively evaluated \textit{Assistant-SteMy's} procedural guidance and documentation during protocol execution and \textit{Peer-SteMy's} experimental record visualization during troubleshooting. These workflows were selected because they require sustained interaction with the system; pilot sessions indicated that additional tasks to assess more of SteMy's roles increased session length and participant fatigue in providing design feedback. Due to participant fatigue, \textit{Peer-SteMy's} literature-search capability and \textit{Manager-} and \textit{Coach-SteMy's} functions were not interactively evaluated because their functions overlap with existing scheduling and literature search assistants (e.g Google Calendars and prompting an LLM to search for literature or procure protocols). We excluded \textit{Dr. SteMy} from evaluation because its analytical capabilities required longitudinal records and accuracy validation beyond the scope of this study. Roles not selected for evaluation were presented through video demonstrations to elicit conceptual design feedback rather than evaluate performance. We standardized interactive testing on a laptop to focus on agent support rather than modality-specific effects and to avoid anchoring participants to our proposed interaction modalities.} \modified{Figure \ref{fig:stemy-evaluation-interfaces} illustrates the \textit{Assistant-SteMy} and \textit{Peer-SteMy} interfaces used by participants during S1 and S2, respectively.}

\subsection{Participants.}
Eleven stem cell researchers aged 20--34 years ($M=26.55$, $SD=5.68$; 5 female, 6 male) were recruited from a university-affiliated cardiovascular research center and nearby university laboratories. We summarized the participants' background in Table \ref{tab:userstudy-demographics}. Participants were compensated \$25 USD per hour.

\begin{table}[t]
\centering
\caption{\textbf{User study participant demographics. This table summarizes participant demographics. Columns report participant ID, role in the laboratory, length of experience working with stem cells, laboratory affiliation (differentiated by letters to protect participant confidentiality), and gender.}}
\resizebox{\columnwidth}{!}{%
\begin{tabular}{l c c c c}
\toprule
\textbf{ID} & \textbf{Role} & \textbf{Years Exp.} & \textbf{Lab} & \textbf{Gender} \\
\midrule
P1 & Post-Doctoral Fellow & Multiple Years & Lab A & M \\  
P2 & Undergraduate & Multiple Years & Lab B & M \\ 
P3 & Graduate Student & Multiple Years & Lab C & F \\ 
P4 & Research Intern & A Month to A Year & Lab D & F \\ 
P5 & Research Intern & A Month to A Year & Lab A & M \\
P6 & Graduate Student & Multiple Years & Lab E & M \\ 
P7 & Graduate Student & Multiple Years & Lab C & F \\
P8 & Undergraduate & A Month to A Year & Lab F & M \\ 
P9 & Scientists & A Month to A Year & Lab G & F \\ 
P10 & Post-Doctoral Fellow & Multiple Years & Lab E & M \\
P11 & Undergraduate & Multiple Years & Lab G & F \\
\bottomrule
\end{tabular}%
}

\label{tab:userstudy-demographics}
\end{table}

\subsection{Study Procedure}
\modified{Each session lasted approximately 90 minutes. The first 70 minutes comprised an interactive evaluation that included brief pre- and post-task interviews (5–10 minutes). The final 20 minutes comprised a semi-structured interview that included demo videos (10 min). In a within-subjects design, participants completed two tasks: protocol execution (S1) and experiment troubleshooting (S2). All participants completed S1 before S2 and performed each task with SteMy (C1) and without SteMy (C2). Condition order (C1/C2) was randomized across participants and held constant across both tasks for each participant.}

\modified{To reduce practice effects and avoid systematically pairing either version with SteMy, we used two versions of each task: Protocols A and B for S1 and Situations A and B for S2. Each participant completed one version per condition. Participants were assigned approximately evenly across four sequences that crossed condition order with A/B order (Table~\ref{tab:counterbalancing}). Each participant followed the same condition and A/B order in both tasks.}

\modified{We used fictional laboratory scenarios to provide brief context to introduce the study tasks. The scenario prompts are available in the supplemental materials.}

\begin{table}[t]
    \centering
    \caption{\textbf{Participant counts for each counterbalancing sequence, crossing SteMy condition order with protocol order in S1 and S2.}}
    \resizebox{\columnwidth}{!}{%
    \begin{tabular}{cllc}
        \toprule
        \textbf{Sequence} & \textbf{First trial} & \textbf{Second trial} & \textbf{Participants} \\
        \midrule
        1 & Protocol A with SteMy& Protocol B without SteMy & 3 \\
        2 & Protocol B without SteMy & Protocol A with SteMy    & 3 \\
        3 & Protocol A without SteMy & Protocol B with SteMy    & 2 \\
        4 & Protocol B with SteMy    & Protocol A without SteMy & 3 \\
        \midrule
        \textbf{Total} & & & \textbf{11} \\
        \bottomrule
    \end{tabular}%
    }
    \label{tab:counterbalancing}
\end{table}

\modified{\subsubsection{First simulated task (S1: Protocol execution)}In S1, participants followed and performed a simulated laboratory protocol. With SteMy, \textit{Assistant-SteMy} guided participants through the procedure, provided step-specific information and tools such as timers, and captured requested experimental information; without SteMy, participants completed the other assigned protocol using a paper protocol and conventional tools. Both protocols (available in the Supplemental Materials) were designed to be comparable in difficulty and task structure, incorporating six to seven procedural steps, two calculation steps, two to three timed steps, a documentation goal, and a critical preparation step.}

\modified{\subsubsection{Second simulated task (S2: Experiment troubleshooting)} In S2, participants examined experimental records containing a planted error and attempted to identify its source. For each troubleshooting situation (A or B), the same underlying records were used in both conditions. With SteMy, \textit{Peer-SteMy} surfaced and visualized relevant information from those records. Without SteMy, participants reviewed the records independently in a simulated laboratory notebook. Each situation documented three iterations of an immunostaining experiment and contained one error selected before participant testing: either use of an incorrect secondary antibody or omission of a permeabilization step. We selected these errors as plausible wet-lab mistakes that could both produce little or no fluorescence in the scenarios presented. The shared result meant that the fictional fluorescence outcome presented did not distinguish the two errors. Situation assignments were counterbalanced across conditions (Table~\ref{tab:counterbalancing}), and the scenario materials are provided in the Supplemental Materials.}

The SteMy interfaces and interaction workflows used in these tasks (S1 and S2) are illustrated in Figure~\ref{fig:SteMyv2_screen} and \ref{fig:stemy-evaluation-interfaces}, with complete task procedures, materials, and participant instructions provided in the Supplemental Materials. \modified{Table~\ref{tab:study-evaluation-summary} summarizes the tasks, conditions, baselines, participant numbers, and evaluation measures for both scenarios.}

Baselines reflected practices observed during fieldwork, researchers used memorized or paper protocols during execution and relied on recollection and chronologically organized laboratory notes for troubleshooting. Accordingly, S1 used a paper protocol and conventional tools, while S2 used a simulated chronological laboratory notebook.

\begin{table*}[t]
    \centering
    \caption{\modified{\textbf{Summary of SteMy v2 interactive evaluation.
S1 and S2 used a within-subjects design comparing C1
(with SteMy) and C2 (without SteMy).}}}
    \small
    \renewcommand{\arraystretch}{1.15}

    \begin{tabularx}{\textwidth}{
        @{}p{0.19\textwidth}XX@{}
    }
        \toprule
        \modified{\textbf{Evaluation detail}} &
        \modified{\textbf{S1: Protocol execution}} &
        \modified{\textbf{S2: Experiment troubleshooting}} \\
        \midrule

        \modified{SteMy component} &
        \modified{\textit{Assistant-SteMy}} &
        \modified{\textit{Peer-SteMy}} \\

        \modified{Task} &
        \modified{Execute a simplified, researcher-designed laboratory
        protocol involving media preparation, calculations,
        timed procedures, documentation, and critical timing
        constraints.} &
        \modified{Identify a planted error in a simulated stem cell
        experimental record.} \\

        \modified{C1: With SteMy} &
        \modified{Interactive procedural guidance, timers, and
        documentation support.} &
        \modified{Experimental record visualization for troubleshooting.} \\

        \modified{C2: Baseline} &
        \modified{Paper protocol with writing utensils.} &
        \modified{Simulated laboratory notebook.} \\

        \modified{Participants} &
        \modified{$N = 11$ recruited} &
        \modified{$N = 11$ recruited} \\

        \modified{Performance measures} &
        \modified{Task completion time; number and types of errors.} &
        \modified{Number of troubleshooting attempts; correct error
        identification; time to correct solution.} \\

        \modified{Experience measures} &
        \modified{NASA-TLX and scenario-specific measures (C1/C2);
        SUS, USE, and trust (C1 only).} &
        \modified{NASA-TLX and scenario-specific measures (C1/C2);
        SUS, USE, and trust (C1 only).} \\

        \bottomrule
    \end{tabularx}

\label{tab:study-evaluation-summary}

    \label{tab:study-evaluation-summary}
\end{table*}

\subsubsection{Video demonstration and semi-structured interview} After completing the study tasks described above, we moved to the semi-structured interview. The semi-structured interview lasted approximately 20 minutes. Participants first viewed a brief video demonstrating the full SteMy v2 concept (approx. 10 min), including \textit{Default-SteMy (homepage), Coach-SteMy, Manager-SteMy, Assistant-SteMy, Peer-SteMy,} and \textit{Dr. SteMy}. We then asked participants about their perceptions of the proposed forms of agent support, including features they valued or found undesirable and what they would add, modify, or remove. 

\modified{Of the 11 recruited participants, P1 and P2 stopped S1 early due to system failures. We excluded both from the S1 duration analysis and retained their recorded execution errors. We retained P2's S1 NASA-TLX responses and ratings of perceived management and tracking support because P2 had substantial interaction with SteMy before stopping. P1 had minimal interaction with SteMy and did not contribute to the S1 analyses of NASA-TLX, perceived management and tracking support, trust, USE, or SUS. P1 also experienced a system failure in S2 and did not contribute S2 data. P2 completed S2, and we retained P2's troubleshooting data. Because P7 misunderstood the S2 task, we excluded P7 from the troubleshooting time, troubleshooting accuracy, and NASA-TLX analyses. We retained P7's S2 ratings of perceived optimization and feedback. P11's S1 trust, USE, and SUS data were unavailable because a facilitator error led P11 to complete the wrong questionnaire.}
  
\subsection{Data Collection}

For task scenario 1 (S1), we measured task completion time and the number and type of execution errors. For task scenario 2 (S2), we measured troubleshooting attempts, correct identification of the variance, and time to the correct solution. After each condition, participants completed the NASA-TLX and scenario-relevant custom measures. \modified{NASA-TLX assessed workload dimensions on a 0--100 scale, anchored from very low to very high, except for performance, which ranged from perfect to failure.} In the with-SteMy-condition (C1), they additionally completed the SUS, USE Questionnaire, and Trust in Automation scale. Each scenario concluded with a 5--10-minute semi-structured interview eliciting participants' experiences with and without SteMy and desired system changes. Custom survey instruments are provided in the Supplemental Materials.

\subsection{Analysis}

\subsubsection{Quantitative}
\modified{We used paired-samples \(t\)-tests to compare C1 and C2 on task completion time and error count in S1, and on troubleshooting accuracy and time to reach the correct answer in S2. We also used paired-samples \(t\)-tests to compare NASA-TLX scores and custom measures relevant to each scenario. Overall workload scores were calculated as the mean of the NASA-TLX dimensions retained for each scenario (see Supplemental Materials for exclusion criteria). We calculated S2 accuracy as \(1/n\), where \(n\) is the number of attempts up to and including the first correct answer. Participants who never reached the correct answer received an accuracy score of \(0\%\). Timing and troubleshooting measures were recorded during task execution. We retrospectively coded S1 session recordings to determine each participant’s total error count and the frequency of each error type. We compared total error counts between C1 and C2 using a paired-samples \(t\)-test and summarized error-type frequencies descriptively. Operational definitions and the complete performance logging procedure are provided in the Supplemental Materials. For each scenario (S1 and S2), we report the mean and standard deviation of the SUS, USE, and trust scores.}

\subsubsection{Qualitative}

\modified{We analyzed recorded study-session transcripts using the iterative coding procedure described in Section~3.4.4. Inter-analyst consistency was high (Krippendorff's $\alpha = .857$; full statistics in the Supplemental Materials). Themes were examined for how they reinforced, extended, or challenged the preceding co-design findings.} Analysis identified themes that reinforced, extended, or introduced new considerations relative to the preceding co-design findings.

\section{Results} 

\modified{We report task performance, participant-reported experiences, and six qualitative themes. Table \ref{tab:evaluation-results-summary} summarizes the main quantitative findings across S1 and S2.}

\begin{table*}[t]
    \centering
    \caption{\modified{\textbf{Side-by-side summary of quantitative evaluation findings.
    Arrows indicate changes from without SteMy to with SteMy.
    Bold numerical values indicate statistically significant differences
    ($p < .05$). SUS, USE, and trust were measured only
    in the with-SteMy condition. Values shown are mean scores across participants. See Figures 10–12 for additional statistical details.}}}
    \small
    \begin{tabular}{
        @{}
        p{0.19\textwidth}
        p{0.36\textwidth}
        p{0.36\textwidth}
        @{}
    }
    \toprule
    \modified{\textbf{Measure}} &
    \modified{\textbf{S1: Protocol execution}} &
    \modified{\textbf{S2: Troubleshooting}} \\
    \midrule

    \modified{Evaluated role} &
    \modified{Assistant-SteMy} &
    \modified{Peer-SteMy} \\

    \modified{Task duration} &
    \modified{7.86 $\rightarrow$ 8.58 min
    ($p = .419$; $N=9$)} &
    \modified{\textbf{2.624 $\rightarrow$ 0.740 min}
    ($p = .002$; $N=9$)} \\

    \modified{Task performance} &
    \modified{\textbf{Average error count per person: 1.64 $\rightarrow$ 0.82}
    ($p = .042$; $N=11$)} &
    \modified{Accuracy: 88.89\% $\rightarrow$ 94.44\%
    ($p = .594$; $N=9$)} \\

    \modified{Overall workload (NASA-TLX)} &
    \modified{24.64 $\rightarrow$ 25.02
    ($p = .955$; $N=10$)} &
    \modified{\textbf{25.44 $\rightarrow$ 5.70}
    ($p = .006$; $N=9$)} \\

    \modified{SUS} &
    \modified{53.89 (below benchmark; $N=9$)} &
    \modified{80.50 (above benchmark; $N=10$)} \\

    \modified{USE ratings} &
    \modified{3.01--4.11 ($N=9$)} &
    \modified{4.14--4.42 ($N=10$)} \\

    \modified{Trust} &
    \modified{3.83/5 ($N=9$)} &
    \modified{3.94/5 ($N=10$)} \\

    \midrule

    \modified{\textbf{Key finding}} &
    \modified{Eliminated missed-documentation errors
    but introduced other execution errors.} &
    \modified{Reduced troubleshooting time and workload
    without a significant difference in accuracy.} \\

    \bottomrule
    \end{tabular}

    \label{tab:evaluation-results-summary}
\end{table*}

\subsection{Task Performance}

\modified{During protocol execution (S1), average error count per participant was significantly fewer with SteMy ($M = 0.82$, $SD = 0.60$, \modified{N = 11}) than without SteMy ($M = 1.64$, $SD = 1.36$; $p = .042$, \modified{N = 11}). This reduction was primarily attributable to missed-documentation errors, which occurred eight times without SteMy and did not occur with SteMy. However, incomplete execution occurred more frequently with SteMy (4 vs. 2 occurrences), and the two instances of abandoning the presented method occurred only in the assisted condition. Remaining error types are shown in Figure \ref{fig:task-performance}, with full statistical results and error definitions provided in the Supplemental Materials.} \modified{Differences in individual error-type frequencies are reported descriptively.}

Task duration in S1 did not significantly differ with versus without SteMy (8.58 vs. 7.86 min; $p = .419$, \modified{$N = 9$}). During troubleshooting scenario (S2), participants identified the experimental error significantly faster with SteMy ($M = 0.740$ min, $SD = 0.520$, \modified{$N = 9$}) than without it ($M = 2.624$ min, $SD = 1.329$; $p = .002$, \modified{$N = 9$}), while troubleshooting accuracy did not significantly differ \modified{(94.44\% vs. 88.89\%; $p = .594$, $N = 9$)}.

\begin{figure*}[t]
    \centering
    \includegraphics[width=\textwidth]{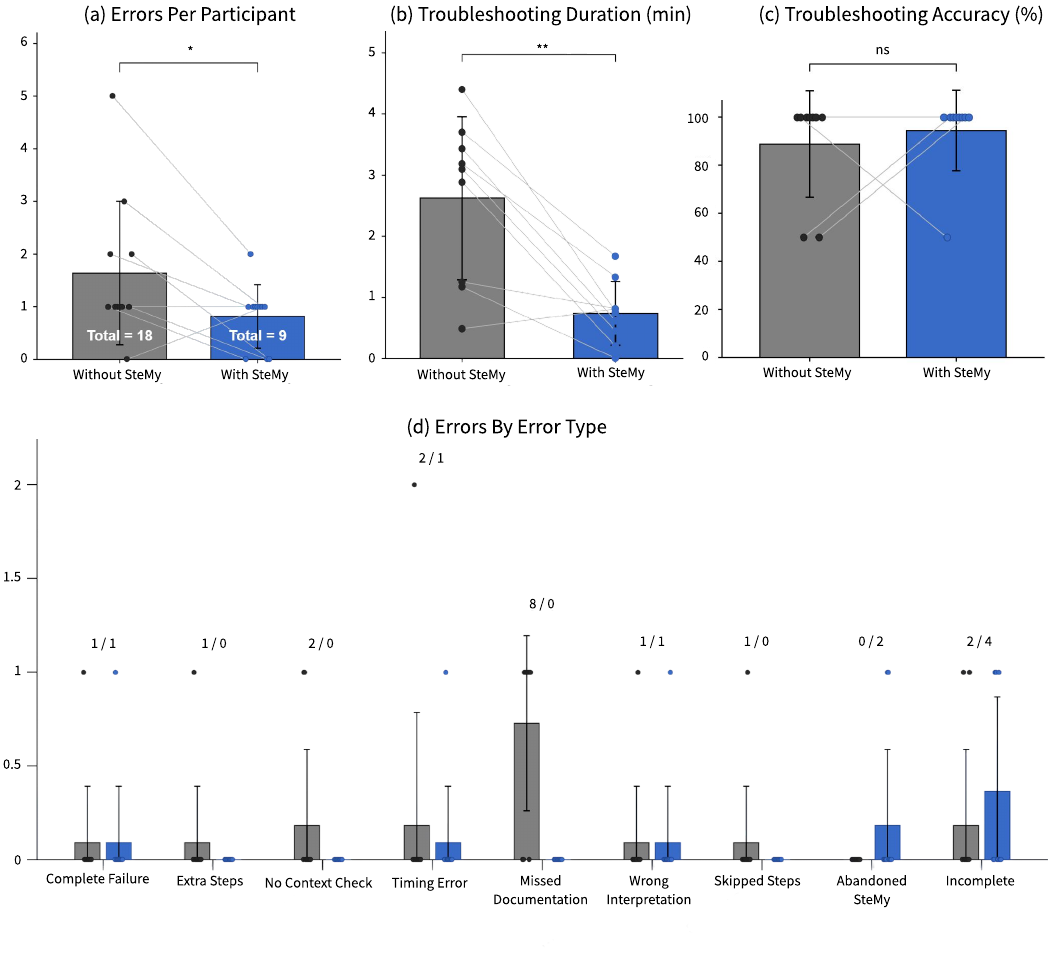}
    \caption{
    \textbf{Task performance with and without SteMy.}
    \textbf{(a)} Total errors per participant during protocol execution \modified{($N = 11$ participants, with and without SteMy)}.
    \textbf{(b)} Time to identify the error during troubleshooting \modified{($N = 9$ participants, with and without SteMy)}.
    \textbf{(c)} Troubleshooting accuracy \modified{($N = 9$ with and without SteMy)}.
    \textbf{(d)} Errors by error type during protocol execution; labels above each category indicate total observed errors (Without SteMy / With SteMy) \modified{($N = 11$ participants, with and without SteMy)}.
    Bars represent means, error bars represent SD, points represent individual participants, and lines connect paired observations.
    $^{*}p<.05$, $^{**}p<.01$; ns = not significant. 
    }
    \Description{Four plots compare task performance without and with SteMy. A shows a significant drop in total execution errors from 18 to 9 across 11 participants. B shows a significant drop in mean troubleshooting time from 2.624 to 0.740 minutes across nine participants. C shows no significant difference in troubleshooting accuracy, which rose from 88.89\% to 94.44\%. D breaks down execution errors by type. Missed documentation fell from eight instances to zero, while incomplete execution rose from two to four. Bars show means, error bars show standard deviations, and connected points indicate paired observations.}
    \label{fig:task-performance}
\end{figure*}

\subsection{Participant-Reported Experiences}

\begin{figure*}[t]
    \centering
    \includegraphics[width=\textwidth]{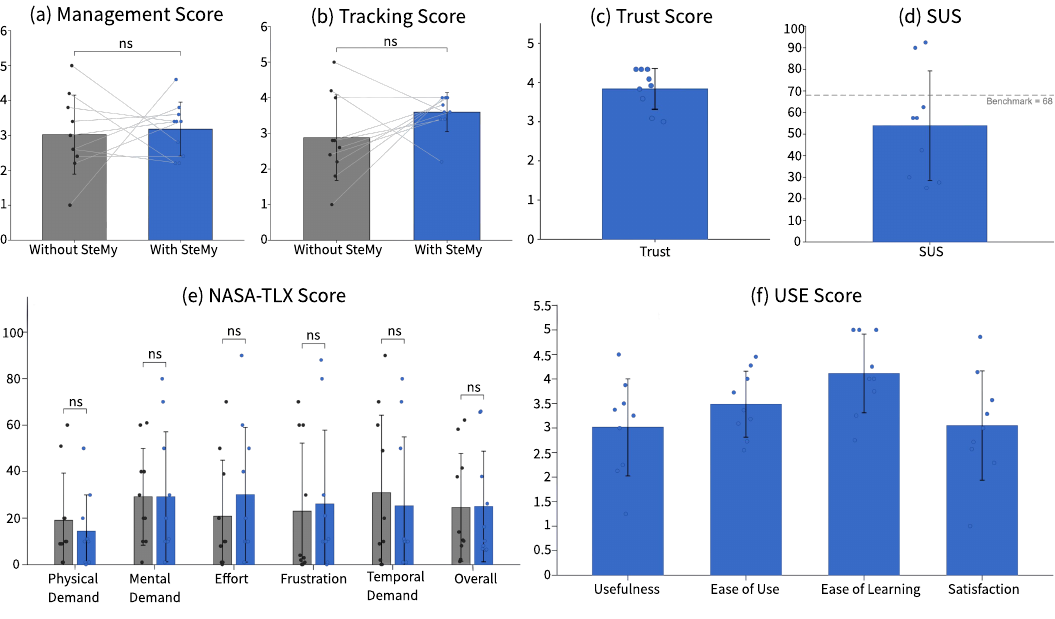}
    \caption{
   \textbf{ Participant-reported experiences with SteMy during protocol execution (S1)}: perceived support for experiment management \modified{($N = 10$ with and without SteMy, \textbf{(a)})} and tracking \modified{($N = 10$ with and without SteMy, \textbf{(b)})}, trust \modified{($N = 9$ with SteMy, \textbf{(c)})}, SUS \modified{($N = 9$ with SteMy, \textbf{(d)})} , NASA-TLX \modified{($N = 10$ with and without SteMy, \textbf{(e)})}, and USE ratings \modified{($N = 9$ with SteMy, \textbf{(f)})}.
    Bars represent means, error bars represent SD, points represent individual participants, and lines connect paired observations.
    The dashed line indicates the SUS benchmark of 68. ns = not significant.}
    \Description{Six plots summarize responses during protocol execution with Assistant-SteMy. A and B show no significant difference in perceived management or tracking support. C shows mean trust of 3.83 out of 5. D shows a mean System Usability Scale score of 53.89, below the benchmark of 68. E shows no significant differences in overall NASA-TLX workload or its subscales. F shows USE questionnaire ratings, with ease of learning highest and usefulness lowest.}
    
    \label{fig:participant-experience-S1}
\end{figure*}

Overall workload for S1 did not differ significantly with SteMy ($M = 25.02$, $SD = 23.80$, \modified{$N = 10$}) versus without SteMy ($M = 24.64$, $SD = 23.17$; $p = .955$, \modified{$N = 10$}), with no significant differences across NASA-TLX subscales (Figure \ref{fig:participant-experience-S1}). \textit{Assistant-SteMy} received mixed-to-positive USE ratings, ranging from 3.01 for Usefulness to 4.11 for Ease of Learning (\modified{$N = 9$}). In S1, \textit{Assistant-SteMy} received a mean SUS score of 53.89 ($SD = 25.31$, \modified{$N = 9$}), below the commonly cited usability benchmark of 68. Perceived procedural management and tracking did not significantly differ between conditions (both $p > .17$, \modified{$N = 10$}; Figure \ref{fig:participant-experience-S1}). Mean trust in \textit{Assistant-SteMy} was 3.83/5 ($SD = 0.52$, \modified{$N = 9$}).

\begin{figure*}[t]
    \centering
    \includegraphics[width=\textwidth]{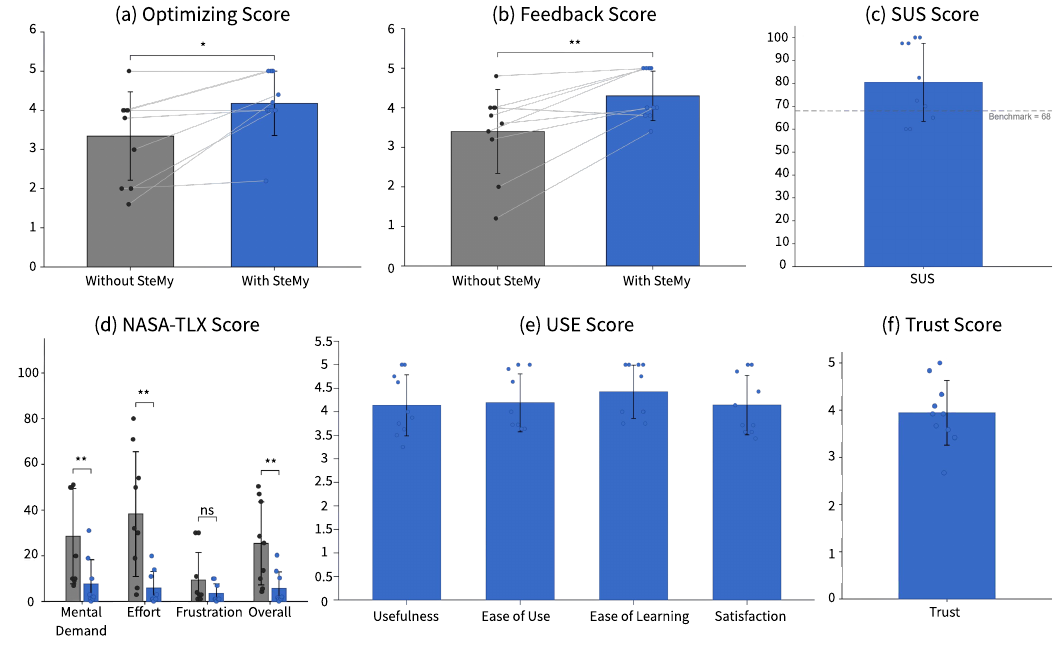}
    \caption{
    \textbf{Participant-reported experiences with SteMy during troubleshooting (S2)}: perceived optimization \modified{($N = 10$ with and without SteMy, \textbf{(a)})} and feedback support \modified{($N = 10$ with and without SteMy, \textbf{(b)})}, SUS \modified{($N = 10$ with SteMy, \textbf{(c)})}, NASA-TLX \modified{($N = 9$ with and without SteMy, \textbf{(d)})}, USE \modified{($N = 10$ with SteMy, \textbf{(e)})}, and trust ratings \modified{($N = 10$ with SteMy, \textbf{(f)})}. Conventions as in Figure \ref{fig:participant-experience-S1}.  
    }
    \Description{Six plots summarize responses during troubleshooting with \textit{Peer-SteMy}. A and B show significantly higher ratings for perceived optimization and feedback support with SteMy. C shows a mean System Usability Scale score of 80.50, above the benchmark of 68. D shows significantly lower mental demand, effort, and overall workload, with no significant difference in frustration. E shows mean USE questionnaire ratings from 4.14 to 4.42. F shows mean trust of 3.94 out of 5.}
    \label{fig:participant-experience-S2}
\end{figure*}

Overall workload for S2 was significantly lower with SteMy ($M = 5.70$, $SD = 7.22$, \modified{$N = 9$}) than without SteMy ($M = 25.44$, $SD = 18.17$; $p = .006$, \modified{$N = 9$}). \textit{Peer-SteMy} received positive USE ratings across all dimensions ($M = 4.14$--$4.42$, \modified{$N = 10$}, Figure \ref{fig:participant-experience-S2}). In S2, \textit{Peer-SteMy} received a mean SUS score of 80.5 ($SD = 16.989$, \modified{$N = 10$}, Figure \ref{fig:participant-experience-S2}), above the commonly cited usability benchmark of 68.  Participants reported significantly greater perceived optimization (4.18 vs.\ 3.34; $p = .019$, \modified{$N = 10$}) and feedback (4.30 vs.\ 3.40; $p = .009$, \modified{$N = 10$}) with SteMy. Mean trust in \textit{Peer-SteMy} was 3.94/5 ($SD = 0.68$, \modified{$N = 10$}). 

\subsection{Qualitative Themes}
\modified{We identified six themes reflecting participants' experiences with the evaluated components, responses to the broader SteMy concept, and preferences for future agent support.}

\subsubsection{Theme 1: No single modality and interface fits the entire workflow; preferences adapt to task, space, and person, while mismatches and breakdowns elicit negative emotions.}

Participants' preferences for interfaces to access SteMy varied across laboratory tasks. \modified{For cognitive and administrative work, five participants explicitly preferred accessing SteMy on a personal computer (P2--3, P5, P9, P10), the remaining participants did not comment on their preference. For hands-on procedures, however, preferences shifted toward more portable interfaces.} Many participants were reluctant to acquire a dedicated tablet and instead preferred devices they already owned, particularly smartphones (P2--P5, P10, P11), which they envisioned providing procedurally relevant information and tools such as timers and calculations. \modified {Five p}articipants also proposed cameras, smart glasses, and augmented reality for capturing experimental activities and/or overlaying information within their field of view (P5--P7, P10, P11). Despite variation in preferred interface, compactness and portability were consistently valued (P1--P11), \modified{consistent with DG.1}. \modified{The exception being that some participants allowed space-occupying} physical automation for predictable and standardized tasks, while preferring not to automate for tasks requiring adaptation and contextual judgment (P6, P10). Across these embodiments, \modified{one} participant wanted the same underlying SteMy intelligence to remain accessible across devices and locations (P7), while others did not comment on this matter. \modified{These preferences extend DG.1 and DG.2 beyond suggesting that SteMy should remain accessible across multiple devices rather than depend on a single embodiment, they also identify which devices suit which tasks.}

Preferences on interaction modality similarly depended on task, space, and individual preferences, \modified{expanding on DG.1 and DG.2}. Participants generally preferred mouse-and-keyboard interaction for cognitive and administrative tasks (P1, P3--P5, P7, P9--P11). All participants were comfortable with or preferred some form of voice interaction (P1--P11). However, \modified{two participants specified expectations for concise voice commands during calculations, documentation, and procedural navigation, while favoring more flexible conversational interaction for questions (P6, P8).} Mismatch in interaction expectations, along with transcription errors, unnecessarily long commands, misinterpretations, and excessive agent speech, were associated with annoyance, frustration, stress, disappointment, and confusion (P3--P5, P7--P10). Participants therefore wanted SteMy to anticipate likely interactions within a procedure, establish clearer expectations for voice interaction and allow researchers to interrupt, correct, or switch modalities when communication failed (P3--P5, P7--P10).

Interestingly, voice was not universally preferred even when hands-free interaction was desirable. Participants identified noisy laboratory environments as potentially problematic for voice interaction (P1, P3--P5, P10, P11) and \modified {two} described speaking aloud around other researchers as socially uncomfortable or \textit{``unnatural''} (P4, P9). In these contexts, participants proposed alternatives including minimal-motion hand gestures (P3, P5), brief non-verbal audio cues (P5), allowing SteMy to automatically progress through predictable portions of a procedure
(P5, P6, P9, P11), and sterile touchscreens or physical buttons within biosafety cabinets (P10). \modified{These findings extend and further clarify the hands-free interaction guideline in DG.1 with more detail on expectations of how agentic AI should behave in different interaction contexts.}

\subsubsection{Theme 2: Effective documentation requires ``extra eyes'' that support in-the-moment capture and correction rather than retroactive error detection.}

A recurring topic was the challenge of effective documentation, \modified{as previously described in DG.3}. As P3 explained, researchers often relied on experience to determine which variables were important to document, \modified{creating documentation bias which} could lead to retrospective \textit{``I wish I wrote that down''} moments when unrecorded details later became relevant. \modified{For this reason, participants emphasized that not just any form of documentation support would suffice.}

Participants questioned documentation approaches requiring deliberate researcher input \modified{(as they experienced with SteMy v2)} because they introduced additional burden and remained limited by what researchers recognized as important to capture. As P10 noted, if researchers did not recognize that something was wrong, SteMy would merely ``always agree with [the researcher].'' Participants therefore proposed that effective documentation would require SteMy to \textit{``see what [they] see''} (P6, P10-11), allowing it to capture the researcher's perspective throughout an experiment with minimal effort, preserve recordings for later review, and translate these observations into machine-readable documentation for subsequent comparison and analysis. \modified{These findings clarify DG.3 by suggesting that autonomous context capture is potentially preferred for documentation, while preserving researcher oversight of scientific interpretation (DG.4) is reinforced.}

\modified{New design expectations also emerged, concerning the actions participants wanted SteMy to take based on the data collected under DG.3,} participants valued retrospective review but emphasized that detecting problems after an experiment could be too late. \modified{P11} therefore wanted SteMy to identify procedural deviations as they occurred and, when possible, warn researchers before an error was made. Here, an \textit{error} is an unintended deviation from the procedure; planned deviations were not counted. 

\modified{P6} further envisioned SteMy helping \textit{``functionalize [qualitative] observations''} by structuring observations that inform experimental decisions but often remain unquantified. In some procedures, biological variability requires researchers to adjust experimental parameters based on visual or experiential cues rather than standardized numerical thresholds. P6 described these judgments as \textit{``vibes based,''} reflecting tacit knowledge developed through experience that is difficult to capture in conventional protocols or documentation. P6 envisioned SteMy capturing these observations alongside subsequent parameter adjustments and experimental outcomes to support more consistent and informed \textit{``judgment calls''} during experiment iterations. \modified{These expectations refine DG.4 by suggesting that agent autonomy may be desirable for capturing observations, describing patterns and identifying potential errors that researchers might otherwise overlook, while preserving human scientific judgment.}

\subsubsection{Theme 3: Longitudinal and shared memory sustain research continuity and connection, allowing AI to provide a persistent presence of researchers who have left the lab, are temporarily unavailable, or whose work serves as a point of reference.}

Participants described research continuity as depending not only on written documentation but also on experiential knowledge that may become inaccessible when researchers leave the lab or are unavailable. P7 envisioned an ``AI mentor'' that could preserve access to a researcher's accumulated experience after they left the lab. \modified{P10} similarly envisioned asking questions such as ``what was different between these [experiments]?''. When relevant knowledge was unavailable, \modified{P9} instead wanted SteMy to ``point you towards who has that information'' and emphasized that they did not want reliance on SteMy to reduce human interaction because it is \textit{``good to talk to people to get information''}. Participants therefore envisioned shared memory as complementing rather than replacing human knowledge sharing. \modified{These expectations articulate what researchers believe AI could do with the data gathered under DG.3. Beyond collecting experimental records, it could support research continuity, retrospective comparison, and knowledge sharing among researchers. They also introduce a new role for SteMy, to stand in for a lab member who is absent and connect people.}

\subsubsection{Theme 4: Researchers welcome transparency and comparison within the lab but expect permission-based sharing beyond it.}

Building on Theme 3's emphasis on shared knowledge and memory, participants also raised important questions about the boundaries of information sharing and privacy. \modified{Two p}articipants welcomed full transparency about experiments within their own laboratories, including sharing mistakes, protocols, and experimental information with lab members and principal investigators (P3, P10). P3 framed such transparency as a way of ``making my science better.'' \modified{P7} described preferring permission-based sharing beyond their own laboratories, particularly for confidential or unpublished data. Preferences also depended on what was recorded; some participants were comfortable capturing their hands and field of view but not their face or body (P3, P5). \modified{These findings introduce privacy and permission considerations absent from the preliminary design guidelines.}

\subsubsection{Theme 5: Assistance should adapt to researchers' workflows, experience, and needs rather than remain fixed.}

\modified{All participants perceived} the presented SteMy roles as useful, although \textit{Assistant-SteMy's} step-by-step procedural guidance received the most criticism and was described as slowing participants down (P5) or becoming ``annoying'' (P7, P9). Participants also wanted to preview upcoming steps to anticipate and prepare for subsequent activities, particularly during waiting periods (P4, P6-P11).

Participants emphasized that procedural support should accommodate multitasking during waiting periods. As P6 explained, researchers might perform another protocol during a 30-minute incubation, motivating support for coordinating overlapping experimental activities (P6, P8). However, participants valued structured walkthroughs when learning unfamiliar procedures but increasingly preferred observational and on-demand assistance as procedures became familiar. As P7 explained, instructions for procedures they already knew ``would annoy me.'' Experienced participants preferred maintaining their own procedural flow \modified{requesting assistance to fit these rhythms} while SteMy remained available for documentation, deviation detection, calculations, timers, and other on-demand support. As P9 described, they would rather \textit{``listen to music or a podcast''} than continuously listen to SteMy.

\modified{Two p}articipants did not anticipate using all SteMy features equally or at all times and proposed organizing functionality as a collection of apps or widgets, allowing frequently used features to be prioritized while retaining access to others (P2, \modified{P5}). \modified{These findings extend DG.5 from personalizing functionality to personalizing how assistance is delivered.}

\subsubsection{Theme 6: ``Suggest and Point'': Trustworthy assistance through verifiable suggestions and at-a-glance visualizations.}

Participants expressed caution about becoming overly ``reliant'' (P9) on generative AI, but also valued its potential to surface relevant possibilities they might not independently consider (P10) and accelerate information seeking (P7). P10 contrasted AI with conventional search, noting that researchers may search primarily within what they are already considering, whereas AI could surface contradictory or tangential information they might otherwise overlook. P7 described their preferred interaction as ``suggest and point'', where SteMy should provide a small number of plausible explanations, direct researchers to supporting evidence, and allow them to ``double check [themselves].'' When asked what they would do if they disagreed with SteMy, P7 responded, ``Then I believe in myself.'' P7 described this as an iterative process in which SteMy would consider the researcher's interpretation and use it to generate subsequent suggestions. Participants preferred receiving a small number of relevant suggestions at a time rather than extensive information requiring time-consuming review (P7, P10). They also valued at-a-glance visualizations, including trend lines (P3--P11) and visual contrast (P3), to rapidly evaluate experimental evidence. \modified{These findings refined DG.4, and revealed new insights on acceptable autonomy. In contrast to the concerns about AI-generated interpretations expressed during co-design, ``Suggest and Point'' was proposed to balance the benefits of rapid information access with the need to mitigate overreliance on AI during user study.}

\section{Discussion}
\begin{figure*}[t]
    \centering
    \includegraphics[width=\textwidth]{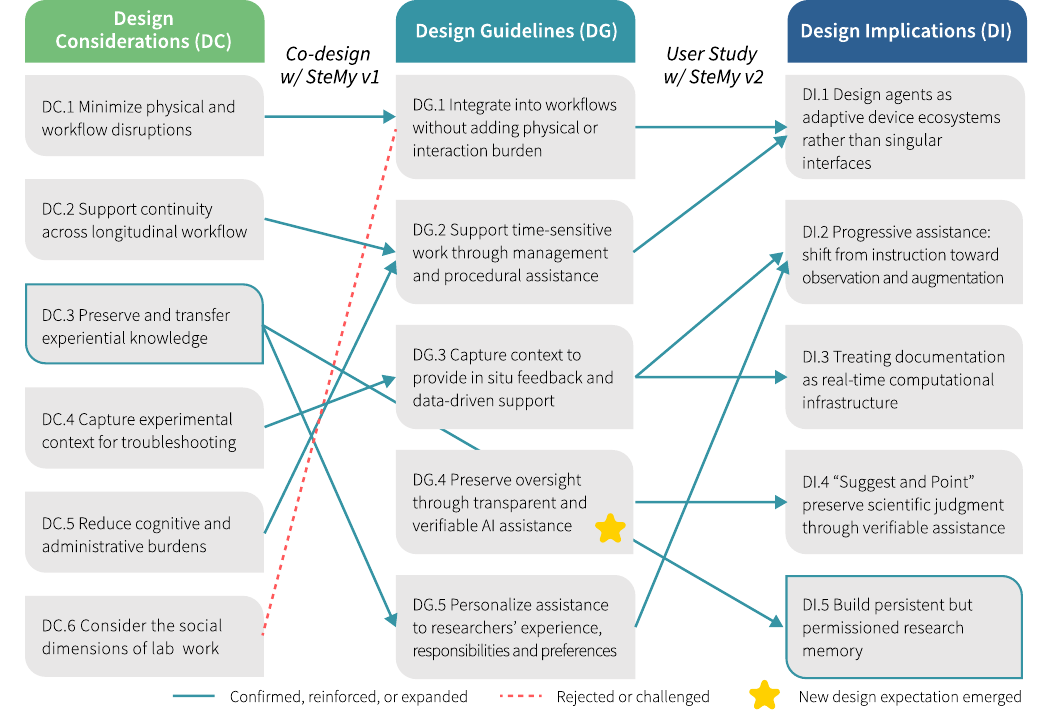}
    \caption{\textbf{Evolution of design knowledge across field observations, co-design, and user evaluation.}
    Initial design considerations (DC.1--DC.6) informed the preliminary design guidelines (DG.1--DG.5) through co-design with SteMy v1. Subsequent evaluation of SteMy v2 informed five design implications (DI.1--DI.5). Green arrows indicate expectations that were reinforced or extended, red dashes indicate expectations that were challenged, and yellow stars identify newly emerged design expectations. DC.3 and DI.5 are outlined in blue solely to highlight their connection.}
    \Description{Three-column diagram traces six field-derived design considerations through five co-design guidelines to five implications from the user study. Solid arrows show ideas that were reinforced or extended, a dashed line marks a challenged expectation, and a star marks a newly emerged expectation. Outlined boxes highlight how preserving and transferring experiential knowledge informed the implication for persistent research memory with access permissions.}
    \label{fig:design-learning}
\end{figure*}

\modified{Our findings show how expectations for agentic AI in stem cell research evolved across field observations, co-design, and user study (Figure~\ref{fig:design-learning}). Design considerations (DC) were provisional author inputs from field observation, design guidelines (DG) were requirements for SteMy v2 from co-design, and design implications (DI) state what the evaluation added. While some preliminary design expectations were reinforced, others were challenged or extended through direct interaction with SteMy v2. Drawing on these findings, we derive five design implications for agentic AI supporting experimental scientific work, distinguishing observed benefits from proposed capabilities requiring further evaluation. For each implication, we state whether the user study supported it or whether it remains a proposal. We present these design implications alongside a speculative design for SteMy v3 (Figure~\ref{fig:SteMy-v3}), which serves as a conceptual foundation for future evaluation.}

\subsection{From Workflow Challenges to Design Implications} 
\modified{Researchers’ design choices centered on three challenges in stem cell research (Ch1–Ch3). The initial design considerations and co-design guidelines appear to be heavily motivated by these challenges: coordinating longitudinal and time-sensitive work (DC.2, DG.2), preserving experimental context for troubleshooting (DC.4, DG.3–DG.4), and reducing routine work and training burdens (DC.5, DG.5). Across all sessions, participants consistently prioritized support for these workflow challenges over other desirable features, including companionship and social embodiment. The evaluation surfaced a related need to preserve access to a colleague’s expertise after they leave the lab (DC.3). After watching the demo video, all participants saw value in SteMy v2’s capabilities related to addressing these challenges across the research workflow. Their feedback centered on refining the timing, setting, and delivery of the assistance SteMy already offered. Together, these findings provide the context for the five design implications that follow.}

\subsection{Design Implication 1: Design Research Agents as Adaptive Device Ecosystems Rather Than Singular Interfaces}

\modified{In longitudinal wet-lab workflows, the conditions under which researchers interact with an agent can change within a procedure and across stages of an experiment. Similar context may require developers to design agents to preserve the context of the work while allowing the device and interaction modality to change. The field observations pointed to the need for assistance that fits into existing lab routines and preserves continuity as researchers move between activities (DC.1, DC.2, and DC.5). In co-design, researchers prioritized a compact tool that fit their workspace over the social companionship explored in the initial concept (DC.6), shifting the emphasis toward workflow integration and coordination (DG.1 and DG.2). The evaluation made that preference more concrete: while P7 envisioned using the same agent across devices and locations, participants more broadly described modality and interaction preferences that varied with the task, setting, and individual needs (Theme 1). This refines DG.1 and DG.2, but cross-device continuity remains a proposal: it was not implemented or evaluated, and interactive testing used a laptop. Letting researchers switch modalities without losing their place could reduce the effort of interacting with the agent as those conditions change. This extends Scholl et al.'s work on hands-free wet-lab guidance and capture \cite{Scholl2015} by identifying a complementary design problem: how to maintain continuity when the interface that fits one stage becomes impractical in the next. For example, a researcher could plan on a desktop, resume the procedure on a phone or wearable at the bench, and return to desktop visualizations for analysis with the same protocol, progress, and records available.}

\modified{The need to switch modalities can arise even within a single stage. Voice can support hands-free interaction when researchers need to maintain sterility, but noise and shared workspaces can make it unreliable or socially awkward. During the evaluation, transcription errors, misinterpreted commands, and excessive speech caused frustration and hesitation. Agents should therefore support brief, procedure-aware commands, let researchers interrupt or correct the agent, and make it easy to switch to another available modality without losing their place.}

\modified{A conceptual illustration of switching between modalities is presented in Figure \ref{fig:SteMy-v3}(a-c), depicting how interactions adapt to different workspaces and research contexts.}

\subsection{Design Implication 2: Progressive Assistance: Shift from Instruction Toward Observation and Augmentation}

\modified{Design procedural agents to adjust how much guidance they provide as researchers become familiar with a procedure. Field observations and co-design identified the need to support researchers with different levels of experience (DC.3 and DG.5). The evaluation exposed a trade-off (Theme 5). Assistant-SteMy halved execution errors, mostly by preventing missed documentation (Design Implication 3), but its step-by-step guidance was described as slowing participants down (P5) or ``annoying'' (P7, P9). Task duration and workload did not differ significantly, and Assistant-SteMy received a mean System Usability Scale score of 53.89 (below benchmark). Ratings of perceived support for experimental management and tracking did not differ significantly between conditions (both $p > .17$). Together, these findings suggest tailoring guidance to researchers' familiarity with the procedure and offering step-by-step support where they need it most. Participants found step-by-step support disruptive during familiar procedures. The study thus supports the limits of fixed step-by-step guidance, while tapering guidance over repeated runs remains a proposal.}

\modified{Zhang et al. found that users could adjust their reliance on AI when they recognized where its expertise complemented their own \cite{Zhang2022}. In a programming study, Pu et al. found that proactive AI assistance improved efficiency compared with prompt-only assistance, while also introducing workflow disruptions \cite{Pu2025AssistanceOrDisruption}. Amershi et al.'s human-AI interaction guidelines recommend timing assistance based on the user's context and making unwanted assistance easy to dismiss and errors easy to correct \cite{Amershi2019}. Our findings point to a related design problem in longitudinal wet-lab work: the same researcher may need different levels of assistance as they gain experience or encounter an unfamiliar step in an otherwise routine protocol. Throughout a procedure, the agent can record experimental context, answer questions on demand, and flag time-sensitive steps or deviations. As researchers become more familiar with the procedure, it can offer fewer unsolicited step-by-step prompts while keeping detailed guidance available on request.}

\modified{Across repeated runs, an agent could use researchers' requests for help and explicit feedback to learn where they want guidance. For example, it could taper routine prompts for familiar steps while keeping detailed guidance available when a protocol changes or a researcher returns to a technique they use infrequently. Researchers should be able to request more or less guidance at any step and revise what the agent remembers about their preferences.}

\modified{Progressive assistance should also account for overlapping procedures. Participants described using incubation periods to work on other experiments. An agent could track those procedures in parallel, remind researchers when a time-sensitive step is due, and show where they left off when they return. The timing of assistance should therefore reflect both what the researcher needs help with and what else they are doing at that moment. A mature procedural agent may therefore resemble an attentive laboratory partner rather than an interactive protocol, providing assistance when needed.}

\modified{We illustrate adaptive assistance through widgets in Figure \ref{fig:SteMy-v3}(d--f), where different widget configurations reflect varying levels of agent assistance.}

\subsection{Design Implication 3: Treat Documentation as Real-Time Computational Infrastructure}

\modified{Design experimental records so they can support decisions while an experiment is underway and after it ends. When observations are linked to the relevant step, sample, and run, an agent can use them to show what happened, flag a deviation while there is still time to respond, or help researchers compare runs during troubleshooting. Field observations and co-design identified the difficulty of documenting work while performing it (DC.4 and DG.3). In the controlled execution task (S1), participants made eight missing documentation errors without SteMy and none with it, illustrating the value of linking capture to the procedure. S1 thus supports step-linked capture, while the autonomous observation, real-time deviation detection, and cross-experiment analysis participants proposed (Theme 2) remain proposals.}

\modified{Theme 2 surfaced a limitation of relying on researchers to decide what to record. P3 explained that experience guides which details seem worth documenting, even though an unrecorded detail may become important only after an unexpected result. P10 raised a related concern: if the researcher does not notice a deviation, an agent that depends on their input may miss it too. Participants therefore envisioned an agent as an additional observer that could capture context they might otherwise overlook. Designers could make these records reviewable by linking structured entries to the original observation and letting researchers correct what was captured or add context about why a deviation was intentional.}

\modified{Prior work has established the importance of contextualizing research documentation by connecting observations with research artifacts \cite{Yeh2006}, supporting hands-free capture and guidance in wet labs \cite{Scholl2015}, and providing researchers with practical incentives to document their work \cite{Feger2019}. Our findings extend these design principles by suggesting how documentation could provide both immediate and longitudinal value in wet-lab research: an observation recorded during execution can help a researcher check a deviation in the moment and later determine whether it recurred across runs. For example, a system could attach a timing deviation to the relevant step and sample, surface it while the researcher can still respond, and make it retrievable during later comparisons.}

\modified{Autonomous observation and deviation detection represent opportunities for future research, particularly regarding sensing reliability and appropriate boundaries for agent intervention. We illustrate this design implication in Figure~\ref{fig:SteMy-v3}(b--c), where observations captured through wearable recording glasses during a procedure are subsequently shared and discussed among researchers.}

\subsection{Design Implication 4: ``Suggest and Point'': Preserve Scientific Judgment Through Verifiable Assistance}

\modified{Research agents should broaden the set of explanations researchers consider and make each suggestion quick to check. During co-design, researchers wanted to retain authority over scientific interpretation (DG.4). In the evaluation, participants clarified what useful assistance could look like (Theme 6). P10 noted that researchers tend to search within the possibilities they already have in mind, while an agent could surface contradictory or unexpected evidence. P7 described a preferred interaction as ``suggest and point'': offer a small number of plausible explanations, point to the evidence behind each, and let the researcher decide what warrants further investigation. With \textit{Peer-SteMy}, troubleshooting time decreased from 2.624 to 0.740 minutes and workload from 25.44 to 5.70, while troubleshooting accuracy did not significantly differ. \textit{Peer-SteMy} also received a mean SUS score of 80.5 (above benchmark). Participants rated perceived optimization and feedback significantly higher with Peer-SteMy than without it ($p = .019$ and $p = .009$, respectively). These results support evidence-oriented assistance for troubleshooting time and workload but not accuracy, and because S2 compared Peer-SteMy with manual review of experimental notes, they may reflect organized access to records as much as the agentic design (see Limitations).}

\modified{For designers, this could mean putting a suggestion and the evidence needed to assess it in the same view. For example, if an agent flags a variable that changed between a successful and an unsuccessful run, it could highlight that difference, show any runs that do not fit the pattern, and link directly to the original records. A side-by-side comparison or trend plot can help the researcher assess the suggestion at a glance. The goal is to make experimental evidence easy to inspect directly. If a researcher offers a different interpretation, the agent can use it to guide the next round of suggestions while leaving the scientific judgment to the researcher. When the available records cannot distinguish between explanations, the agent should say so and point to a record, colleague, or follow-up check that could help resolve the uncertainty.}

\modified{Prior work has highlighted the challenges of supporting appropriate reliance on AI, showing that interventions that reduce overreliance do not necessarily improve appropriate reliance \cite{Bo2025}, and that linking claims to evidence can lower reported trust without changing reliance behavior, potentially due to the effort required to inspect that evidence \cite{MartinBoyle2026}. Our findings build on these insights by suggesting a practical design priority for experimental troubleshooting: evidence should not only be traceable but also quick to inspect, allowing researchers to determine what to investigate next.}

\modified{These results do not establish that AI-generated scientific interpretations are consistently accurate or that such assistance improves experimental outcomes. Whether this interaction helps researchers evaluate competing explanations or improve experimental outcomes in open-ended investigations remains to be tested. We illustrate this ``suggest and point'' concept in Figure~\ref{fig:SteMy-v3}(c), where SteMy proposes a solution and visualizes the supporting evidence to facilitate rapid investigation and verification.}

\subsection{Design Implication 5: Build Persistent but Permissioned Research Memory}

\modified{Design research memory for handoffs between experiments and between people. During fieldwork, we first saw the value of sharing practical experience when lab members’ absences made it harder for others to draw on their expertise (DC.3). Co-design surfaced two related needs. Researchers wanted to exchange data to compare results (DG.3), and novice researchers wanted more training support (DG.5). Sharing firsthand experience remained implicit in both co-design findings. It became explicit during the evaluation, when participants described the difficulty of documenting tacit knowledge and using written records to reconstruct missing details. Participants wanted to recover observations from earlier runs, understand how procedures had changed, and locate relevant expertise when a colleague was unavailable or had left the lab (Themes 3 and 4). Prior work has highlighted the importance of preserving evolving workflows to support reuse across contexts \cite{Chen2026} and maintaining traceability between generated claims and their source evidence \cite{MartinBoyle2026}. Our findings bring these principles together and extend them to shared research settings, where the usefulness of a record depends not only on what it preserves but also on who contributed it and who can retrieve it.}

\modified{Preserve enough context for someone who was absent to interpret the record. For example, when a researcher revisits an earlier procedure, the agent could show a colleague's note alongside the relevant run and protocol version. The interface should distinguish what a researcher documented, what the system observed, and what the agent inferred. When the record leaves a question unresolved, the agent can serve as the GPS participants envisioned by pointing to a person, experiment, or document that could help answer it.}

\modified{Give researchers and laboratories control over what is retained, who can access it, and how it can be reused. Participants' willingness to share within the lab did not always extend beyond it, particularly for confidential or unpublished work. A system could let researchers keep working notes private, share selected records with lab members, and require a separate decision before those records are shared externally or reused for another purpose. Access should follow the source record when an agent retrieves or summarizes it.}

\begin{figure*}[t]
    \centering
    \includegraphics[width=\textwidth]{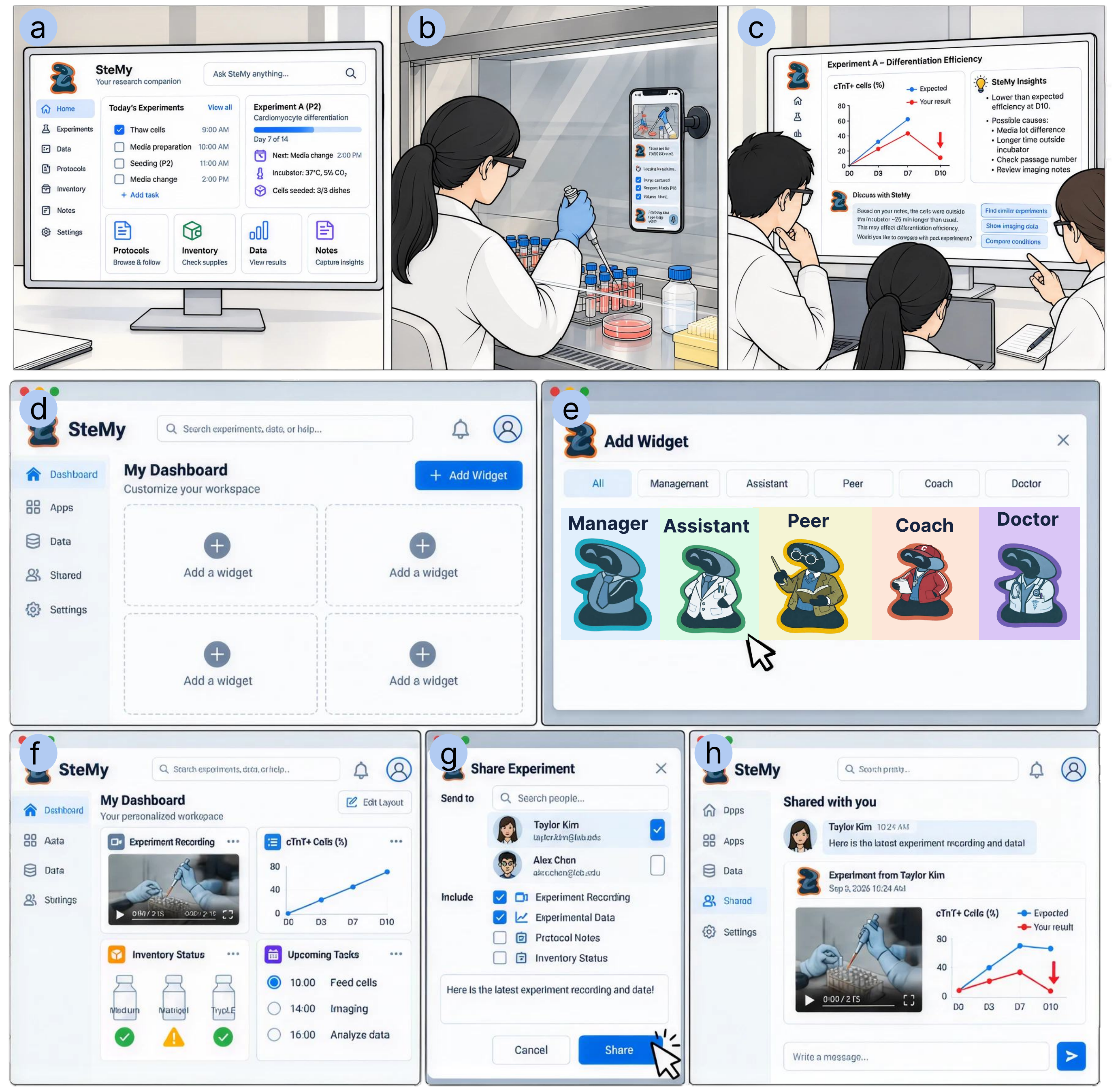}
    \caption{
    \textbf{SteMy v3.} Proposed design synthesizing the five design implications: a desktop-based workspace (A), situated capture and assistance during execution (B), evidence-grounded suggest and point troubleshooting (C), a configurable widget workspace (D–F), and permissioned sharing across researchers (G–H).
    }
    \Description{Eight panels illustrate the proposed SteMy v3. A shows a desktop workspace for planning and reviewing experiments. B shows a phone beside a biosafety cabinet for capturing and assisting with bench work. C shows researchers reviewing troubleshooting suggestions alongside supporting data. D through F show an empty dashboard, a widget picker organized by SteMy role, and a configured dashboard with recordings, trends, inventory, and upcoming tasks. G and H show a sender selecting what experimental materials to share and a collaborator viewing the shared recording and data.}
    \label{fig:SteMy-v3}
\end{figure*}

\modified{The usefulness of these recommendations during repeated experimental cycles and personnel handoffs, including how well the proposed access controls fit laboratory practice, remains to be evaluated. We illustrate this permissioned memory concept in Figure~\ref{fig:SteMy-v3}(g--h), showcasing controlled data sharing and the transfer of first-person (POV) experiences among researchers.}

\subsection{Limitations and Future Work}

\subsubsection{Simulated scenarios} Our controlled, simulated scenarios enabled systematic comparisons with and without SteMy but did not capture the interruptions, complexity, or extended timescales of real-world stem cell research. Future work should implement SteMy v3 and evaluate its proposed capabilities longitudinally within real-world research workflows.

\modified{\subsubsection{Attributing benefits to individual features} Comparing \textit{Peer-SteMy} with manual record review evaluated the integrated interface without isolating the contributions of agentic assistance, information organization, or visual cues to time savings. For example, \textit{Peer-SteMy} highlighted changes across runs, including routine differences such as cell passage number, but participants still determined which changes explained failures. Future comparisons with a visualization-only interface using identical records and highlighting, and a conventional LLM assistant given the same records, could isolate these contributions beyond our comparison with conventional laboratory practices.}

\modified{\subsubsection{Sample size and transferability} Although cell culture and biological variability shape the identified interaction requirements, task-dependent assistance, evidence provenance, and contextual documentation may inform other scientific workflows involving physical activity and expert judgment. However, our small sample limits generalizability, and our design implications reflect the stakeholders and workflows studied rather than universal requirements. With only nine paired S2 observations, \textit{Peer-SteMy's} effect on troubleshooting accuracy remains uncertain. Future studies should recruit larger samples across laboratories, institutions, and scientific domains to assess transferability.}

\modified{\subsubsection{Long-term deployment} Future work should evaluate the system's reliability and performance through deployment in routine laboratory workflows and examine how it can be integrated responsibly into scientific practice.}

\section{Conclusion}

\modified{Through 10 months of embedded observation, participatory co-design with eight stem cell researchers, and evaluation with 11 researchers, we investigated how agentic AI can support longitudinal, time-sensitive, and physically constrained stem cell research workflows. This process informed the iterative design and evaluation of SteMy, an agentic AI system for experimental research. Our evaluation demonstrated reduced missed-documentation during simulated protocol execution and faster, lower-workload troubleshooting, while revealing the importance of adapting assistance to researchers' tasks, environments, and expertise. We derive five design implications: adaptive device ecosystems, progressive assistance, real-time computational documentation, ``suggest and point'' interaction, and persistent, permissioned research memory. Together, these findings inform the future design of scientific agents that support experimental work while preserving researcher judgment and control.}

\begin{acks}
We extend our sincere gratitude to Arissa J. Sato, Dakota Sullivan, Xinyu Wang, Michael F. Xu, Heidi Spalitta, Yeanne Hwang, Evan He, Andrew Lou, Erimias Zemen, Avianna Meder, Noel Lee, and Evan Zheng for generously contributing their time, creativity, and valuable perspectives to this research. 

We would also like to thank the People and Robots Laboratory and the Kamp Laboratory at the University of Wisconsin–Madison for their invaluable feedback, support, and contributions throughout this research. 

Generative AI (OpenAI’s ChatGPT) was used to assist in the creation of illustrative elements in Figures 1, 2, 6, and 14. All AI-generated content was reviewed by the authors for accuracy.

This work was supported by the National Institutes of Health under Award Number 1R01HL184472-01A1 (BM, TJK and JZ). 
\end{acks}

\balance
\bibliographystyle{ACM-Reference-Format}
\bibliography{sample-base}

@article{Volpato2020,
    author = {Volpato, Viola and Webber, Caleb},
    title = {Addressing variability in iPSC-derived models of human disease: guidelines to promote reproducibility},
    journal = {Disease Models \& Mechanisms},
    volume = {13},
    number = {1},
    pages = {dmm042317},
    year = {2020},
    month = {01},
    issn = {1754-8403},
    doi = {10.1242/dmm.042317},
    url = {https://doi.org/10.1242/dmm.042317},
    eprint = {https://journals.biologists.com/dmm/article-pdf/13/1/dmm042317/3484498/dmm042317.pdf},
}

@article{Cheng2023,
author = {Cheng, Yu-Shan and Xu, Miao and Chen, Guibin and Beers, Jeanette and Chen, Catherine Z. and Liu, Chengyu and Zou, Jizhong and Zheng, Wei},
title = {A Protocol for Culture and Characterization of Human Induced Pluripotent Stem Cells After Induction},
journal = {Current Protocols},
volume = {3},
number = {8},
pages = {e866},
doi = {https://doi.org/10.1002/cpz1.866},
url = {https://currentprotocols.onlinelibrary.wiley.com/doi/abs/10.1002/cpz1.866},
eprint = {https://currentprotocols.onlinelibrary.wiley.com/doi/pdf/10.1002/cpz1.866},
year = {2023}
}

@article{Burridge2011,
    doi = {10.1371/journal.pone.0018293},
    author = {Burridge, Paul W. AND Thompson, Susan AND Millrod, Michal A. AND Weinberg, Seth AND Yuan, Xuan AND Peters, Ann AND Mahairaki, Vasiliki AND Koliatsos, Vassilis E. AND Tung, Leslie AND Zambidis, Elias T.},
    journal = {PLOS ONE},
    publisher = {Public Library of Science},
    title = {A Universal System for Highly Efficient Cardiac Differentiation of Human Induced Pluripotent Stem Cells That Eliminates Interline Variability},
    year = {2011},
    month = {04},
    volume = {6},
    url = {https://doi.org/10.1371/journal.pone.0018293},
    pages = {1-16},
    number = {4},

}

@inproceedings{Feger2019,
author = {Feger, Sebastian S. and Dallmeier-Tiessen, S{\"u}nje and Schmidt, Albrecht and Wo{\'z}niak, Pawe{\l} W.},
title = {Designing for Reproducibility: A Qualitative Study of Challenges and Opportunities in High Energy Physics},
year = {2019},
isbn = {9781450359702},
publisher = {Association for Computing Machinery},
address = {New York, NY, USA},
url = {https://doi.org/10.1145/3290605.3300685},
doi = {10.1145/3290605.3300685},
booktitle = {Proceedings of the 2019 CHI Conference on Human Factors in Computing Systems},
pages = {1–14},
numpages = {14},
location = {Glasgow, Scotland Uk},
series = {CHI '19}
}

@article{Evans2018,
  author  = {Evans, Teresa M. and Bira, Lindsay and Gastelum, Jazmin Beltran and Weiss, L. Todd and Vanderford, Nathan L.},
  title   = {Evidence for a mental health crisis in graduate education},
  journal = {Nature Biotechnology},
  year    = {2018},
  volume  = {36},
  number  = {3},
  pages   = {282--284},
  doi     = {10.1038/nbt.4089},
  url     = {https://doi.org/10.1038/nbt.4089},
  issn    = {1546-1696}
}

@article{Pololi_Evans_Civian_Cooper_Gibbs_Ninteau_Dagher_Bloom-Feshbach_Brennan_2023, title={Are researchers in academic medicine flourishing? A survey of midcareer Ph.D. and physician investigators}, volume={7}, DOI={10.1017/cts.2023.525}, number={1}, journal={Journal of Clinical and Translational Science}, author={Pololi, Linda H. and Evans, Arthur T. and Civian, Janet T. and Cooper, Lisa A. and Gibbs, Brian K. and Ninteau, Kacy and Dagher, Rada K. and Bloom-Feshbach, Kimberly and Brennan, Robert T.}, year={2023}, pages={e105}}

@article{Lubega2023,
    doi = {10.1371/journal.pone.0293584},
    author = {Lubega, Nasser AND Anderson, Abigail AND Nelson, Nicole C.},
    journal = {PLOS ONE},
    publisher = {Public Library of Science},
    title = {Experience of irreproducibility as a risk factor for poor mental health in biomedical science doctoral students: A survey and interview-based study},
    year = {2023},
    month = {11},
    volume = {18},
    url = {https://doi.org/10.1371/journal.pone.0293584},
    pages = {1-19},
    number = {11},

}

@article{SASAMATA2021,
title = {Establishment of a Robust Platform for Induced Pluripotent Stem Cell Research Using Maholo LabDroid},
journal = {SLAS Technology},
volume = {26},
number = {5},
pages = {441-453},
year = {2021},
issn = {2472-6303},
doi = {https://doi.org/10.1177/24726303211000690},
url = {https://www.sciencedirect.com/science/article/pii/S2472630322011244},
author = {Miho Sasamata and Daisuke Shimojo and Hiromitsu Fuse and Yohei Nishi and Hidetoshi Sakurai and Tatsutoshi Nakahata and Yukiko Yamagishi and Haruna Sasaki-Iwaoka}
}

@article{Biomolecular2011,
author = {Shushant Jain and David Sondervan and Patrizia Rizzu and Zoltan Bochdanovits and Daniel Caminada and Peter Heutink},
title ={The Complete Automation of Cell Culture: Improvements for High-Throughput and High-Content Screening},

journal = {Journal of Biomolecular Screening},
volume = {16},
number = {8},
pages = {932-939},
year = {2011},
doi = {10.1177/1087057111413920},
    note ={PMID: 21775700},

URL = { 
    
        https://doi.org/10.1177/1087057111413920
    
    

},
eprint = { 
    
        https://doi.org/10.1177/1087057111413920
    
    

}
}

@article{Laboratory2018,
author = {Maciej Daniszewski and Duncan E. Crombie and Rachael Henderson and Helena H. Liang and Raymond C. B. Wong and Alex W. Hewitt and Alice Pébay},
title ={Automated Cell Culture Systems and Their Applications to Human Pluripotent Stem Cell Studies},

journal = {Journal of Laboratory Automation},
volume = {23},
number = {4},
pages = {315-325},
year = {2018},
doi = {10.1177/2472630317712220},
    note ={PMID: 28574793},

URL = { 
    
        https://doi.org/10.1177/2472630317712220
    
    

},
eprint = { 
    
        https://doi.org/10.1177/2472630317712220
    
    

}
}

@ARTICLE{AutomationGap2020,
  
AUTHOR={Holland, Ian  and Davies, Jamie A. },
         
TITLE={Automation in the Life Science Research Laboratory},
        
JOURNAL={Frontiers in Bioengineering and Biotechnology},
        
VOLUME={Volume 8 - 2020},

YEAR={2020},

URL={https://www.frontiersin.org/journals/bioengineering-and-biotechnology/articles/10.3389/fbioe.2020.571777},

DOI={10.3389/fbioe.2020.571777},

ISSN={2296-4185}}

@article{Sparkes2010,
  author    = {Sparkes, Andrew and Aubrey, Wayne and Byrne, Emma and Clare, Amanda and Khan, Muhammed N. and Liakata, Maria and Markham, Magdalena and Rowland, Jem and Soldatova, Larisa N. and Whelan, Kenneth E. and Young, Michael and King, Ross D.},
  title     = {Towards Robot Scientists for autonomous scientific discovery},
  journal   = {Automated Experimentation},
  year      = {2010},
  volume    = {2},
  number    = {1},
  pages     = {1},
  doi       = {10.1186/1759-4499-2-1},
  url       = {https://doi.org/10.1186/1759-4499-2-1},
  issn      = {1759-4499}
}

@article{Soldatova2006,
    author = {Soldatova, Larisa N. and Clare, Amanda and Sparkes, Andrew and King, Ross D.},
    title = {An ontology for a Robot Scientist},
    journal = {Bioinformatics},
    volume = {22},
    number = {14},
    pages = {e464-e471},
    year = {2006},
    month = {07},
    issn = {1367-4803},
    doi = {10.1093/bioinformatics/btl207},
    url = {https://doi.org/10.1093/bioinformatics/btl207},

}

@inproceedings{Khaddor2023,
author = {Khaddor, Ranya and Amrani, Mahacine and Bakkali Yedri, Othman},
title = {Smart laboratory: Building a smart laboratory environment by using AI},
year = {2023},
isbn = {9798400700194},
publisher = {Association for Computing Machinery},
address = {New York, NY, USA},
url = {https://doi.org/10.1145/3607720.3607735},
doi = {10.1145/3607720.3607735},
booktitle = {Proceedings of the 6th International Conference on Networking, Intelligent Systems \& Security},
articleno = {14},
numpages = {8},
location = {Larache, Morocco},
series = {NISS '23}
}

@article{wang2025agenticlab,
  title   = {Agentic Lab: An Agentic-physical AI system for cell and organoid experimentation and manufacturing},
  author  = {Wang, Wenbo and Swain, Simran and Lee, Jaeyong and Lin, Zuwan and Canales, Bradley and Aljovi{\'c}, Almir and Liu, Yaxuan and Li, Qiang and Marin-Llobet, Arnau and Liu, Mai and Gao, Zihan and Liu, Ren and Alvarez-Dominguez, Juan R. and Liu, Jia},
  journal = {bioRxiv},
  year    = {2025},
  doi     = {10.1101/2025.11.11.686354},
  note    = {Preprint}
}

@inproceedings{roohani2025biodiscoveryagent,
  title     = {BioDiscoveryAgent: An AI Agent for Designing Genetic Perturbation Experiments},
  author    = {Roohani, Yusuf and Lee, Andrew and Huang, Qian and Vora, Jian and Steinhart, Zachary and Huang, Kexin and Marson, Alexander and Liang, Percy and Leskovec, Jure},
  booktitle = {International Conference on Learning Representations},
  year      = {2025}
}

@article{ghareeb2026multiagent,
  title   = {A multi-agent system for automating scientific discovery},
  author  = {Ghareeb, Ali E. and Chang, Benjamin and Mitchener, Ludovico and Yiu, Angela and Szostkiewicz, Caralyn J. and Shved, Dmytro and Gyimesi, Gavin J. and Laurent, Jon M. and Wright, Samantha M. and Razzak, Muhammed T. and White, Andrew D. and Finnemann, Silvia C. and Hinks, Michaela M. and Rodriques, Samuel G.},
  journal = {Nature},
  volume  = {655},
  pages   = {497--504},
  year    = {2026},
  doi     = {10.1038/s41586-026-10652-y}
}

@article{huang2025biomni,
  title   = {Biomni: A General-Purpose Biomedical AI Agent},
  author  = {Huang, Kexin and Zhang, Serena and Wang, Hanchen and Qu, Yuanhao and Lu, Yingzhou and Roohani, Yusuf and Li, Ryan and Qiu, Lin and Li, Gavin and Zhang, Junze and Yin, Di and Marwaha, Shruti and Carter, Jennefer N. and Zhou, Xin and Wheeler, Matthew and Bernstein, Jonathan A. and Wang, Mengdi and He, Peng and Zhou, Jingtian and Snyder, Michael and Cong, Le and Regev, Aviv and Leskovec, Jure},
  journal = {bioRxiv},
  year    = {2025},
  doi     = {10.1101/2025.05.30.656746}
}

@article{Maas2026,
    author = {Maas, Renee G C and Denning, Chris and Sluijter, Joost P G},
    title = {Heterogeneity and optimal study design between cell lines in induced pluripotent stem cell-based cardiac disease modeling},
    journal = {Stem Cells Translational Medicine},
    volume = {15},
    number = {2},
    pages = {szag001},
    year = {2026},
    month = {02},
    issn = {2157-6564},
    doi = {10.1093/stcltm/szag001},
    url = {https://doi.org/10.1093/stcltm/szag001},
    eprint = {https://academic.oup.com/stcltm/article-pdf/15/2/szag001/66612334/szag001.pdf},
}

@inproceedings{Yang2020,
author = {Yang, Qian and Steinfeld, Aaron and Ros{\'e}, Carolyn and Zimmerman, John},
title = {Re-examining Whether, Why, and How Human-AI Interaction Is Uniquely Difficult to Design},
year = {2020},
isbn = {9781450367080},
publisher = {Association for Computing Machinery},
address = {New York, NY, USA},
url = {https://doi.org/10.1145/3313831.3376301},
doi = {10.1145/3313831.3376301},
booktitle = {Proceedings of the 2020 CHI Conference on Human Factors in Computing Systems},
pages = {1–13},
numpages = {13},
location = {Honolulu, HI, USA},
series = {CHI '20}
}

@misc{hou2026,
      title={Beyond the Desk: Barriers and Future Opportunities for AI to Assist Scientists in Embodied Physical Tasks}, 
      author={Irene Hou and Alexander Qin and Lauren Cheng and Philip J. Guo},
      year={2026},
      eprint={2603.19504},
      archivePrefix={arXiv},
      primaryClass={cs.HC},
      url={https://arxiv.org/abs/2603.19504}, 
}

@inproceedings{Yang2026,
author = {Yang, Yuting and Wang, Zixin and Ma, Rongjun and Schaub, Florian},
title = {Privacy and Trust vs. Utility: Adoption of Commercial vs. Institutional AI assistants Among University Users},
year = {2026},
isbn = {9798400722783},
publisher = {Association for Computing Machinery},
address = {New York, NY, USA},
url = {https://doi.org/10.1145/3772318.3790881},
doi = {10.1145/3772318.3790881},
booktitle = {Proceedings of the 2026 CHI Conference on Human Factors in Computing Systems},
articleno = {1205},
numpages = {25},
location = {
},
series = {CHI '26}
}

@article{LEE2006,
title = {Are physically embodied social agents better than disembodied social agents?: The effects of physical embodiment, tactile interaction, and people's loneliness in human–robot interaction},
journal = {International Journal of Human-Computer Studies},
volume = {64},
number = {10},
pages = {962-973},
year = {2006},
issn = {1071-5819},
doi = {https://doi.org/10.1016/j.ijhcs.2006.05.002},
url = {https://www.sciencedirect.com/science/article/pii/S1071581906000784},
author = {Kwan Min Lee and Younbo Jung and Jaywoo Kim and Sang Ryong Kim}
}

@article{Ahmed2024,
  author  = {Ahmed, Eshtiak and Buruk, O{\u{g}}uz {`Oz'} and Hamari, Juho},
  title   = {Human--Robot Companionship: Current Trends and Future Agenda},
  journal = {International Journal of Social Robotics},
  year    = {2024},
  volume  = {16},
  number  = {8},
  pages   = {1809--1860},
  doi     = {10.1007/s12369-024-01160-y},
  url     = {https://doi.org/10.1007/s12369-024-01160-y},
  issn    = {1875-4805}
}

@article{Fernando2022,
author = {Fernando L. Montalvo and Giovanna M. Alves and Charlotte A. Payne and Jordan A. Sasser and Daniel S. McConnell and Janan A. Smither},
title ={Trait Loneliness and Social Presence in Human-Human and Human-Robot Interaction},

journal = {Proceedings of the Human Factors and Ergonomics Society Annual Meeting},
volume = {66},
number = {1},
pages = {817-821},
year = {2022},
doi = {10.1177/1071181322661378},

URL = { 
    
        https://doi.org/10.1177/1071181322661378
    
    

},
eprint = { 
    
        https://doi.org/10.1177/1071181322661378
    
    

}
}

@inproceedings{Pereira2014,
author = {Pereira, Andr{\'e} and Prada, Rui and Paiva, Ana},
title = {Improving social presence in human-agent interaction},
year = {2014},
isbn = {9781450324731},
publisher = {Association for Computing Machinery},
address = {New York, NY, USA},
url = {https://doi.org/10.1145/2556288.2557180},
doi = {10.1145/2556288.2557180},
booktitle = {Proceedings of the SIGCHI Conference on Human Factors in Computing Systems},
pages = {1449–1458},
numpages = {10},
location = {Toronto, Ontario, Canada},
series = {CHI '14}
}

@inproceedings{Ananto2021,
author = {Ananto, Rahatul Amin and Young, James E.},
title = {We Can Do Better! An Initial Survey Highlighting an Opportunity for More HRI Work on Loneliness},
year = {2021},
isbn = {9781450382908},
publisher = {Association for Computing Machinery},
address = {New York, NY, USA},
url = {https://doi.org/10.1145/3434074.3447213},
doi = {10.1145/3434074.3447213},
booktitle = {Companion of the 2021 ACM/IEEE International Conference on Human-Robot Interaction},
pages = {457–462},
numpages = {6},
location = {Boulder, CO, USA},
series = {HRI '21 Companion}
}

@inproceedings{William2011,
author = {Gaver, William},
title = {Making spaces: how design workbooks work},
year = {2011},
isbn = {9781450302289},
publisher = {Association for Computing Machinery},
address = {New York, NY, USA},
url = {https://doi.org/10.1145/1978942.1979169},
doi = {10.1145/1978942.1979169},
booktitle = {Proceedings of the SIGCHI Conference on Human Factors in Computing Systems},
pages = {1551–1560},
numpages = {10},
location = {Vancouver, BC, Canada},
series = {CHI '11}
}

@book{Carroll2000,
    author = {Carroll, John M.},
    title = {Making Use: Scenario-Based Design of Human-Computer Interactions},
    publisher = {The MIT Press},
    year = {2000},
    month = {08},
    isbn = {9780262269926},
    doi = {10.7551/mitpress/4398.001.0001},
    url = {https://doi.org/10.7551/mitpress/4398.001.0001},
}

@inproceedings{Chin1997,
author = {Chin, George and Rosson, Mary Beth and Carroll, John M.},
title = {Participatory analysis: shared development of requirements from scenarios},
year = {1997},
isbn = {0897918029},
publisher = {Association for Computing Machinery},
address = {New York, NY, USA},
url = {https://doi.org/10.1145/258549.258654},
doi = {10.1145/258549.258654},
booktitle = {Proceedings of the ACM SIGCHI Conference on Human Factors in Computing Systems},
pages = {162–169},
numpages = {8},
location = {Atlanta, Georgia, USA},
series = {CHI '97}
}

@inproceedings{Koike_2024, series={DIS ’24},
   title={Tangible Scenography as a Holistic Design Method for Human-Robot Interaction},
   url={http://dx.doi.org/10.1145/3643834.3661530},
   DOI={10.1145/3643834.3661530},
   booktitle={Designing Interactive Systems Conference},
   publisher={ACM},
   author={Koike, Amy and Cagiltay, Bengisu and Mutlu, Bilge},
   year={2024},
   month=July, pages={459–475},
   collection={DIS ’24} }

@article{braun2006,
  title={Using thematic analysis in psychology},
  author={Braun, Virginia and Clarke, Victoria},
  journal={Qualitative research in psychology},
  volume={3},
  number={2},
  pages={77--101},
  year={2006},
  publisher={Taylor \& Francis}
}

@inproceedings{Cambre2019,
author = {Cambre, Julia and Liu, Ying and Taylor, Rebecca E. and Kulkarni, Chinmay},
title = {Vitro: Designing a Voice Assistant for the Scientific Lab Workplace},
year = {2019},
isbn = {9781450358507},
publisher = {Association for Computing Machinery},
address = {New York, NY, USA},
url = {https://doi.org/10.1145/3322276.3322298},
doi = {10.1145/3322276.3322298},
booktitle = {Proceedings of the 2019 on Designing Interactive Systems Conference},
pages = {1531–1542},
numpages = {12},
location = {San Diego, CA, USA},
series = {DIS '19}
}

@inproceedings{Pu2025,
author = {Pu, Kevin and Feng, K. J. Kevin and Grossman, Tovi and Hope, Tom and Dalvi Mishra, Bhavana and Latzke, Matt and Bragg, Jonathan and Chang, Joseph Chee and Siangliulue, Pao},
title = {IdeaSynth: Iterative Research Idea Development Through Evolving and Composing Idea Facets with Literature-Grounded Feedback},
year = {2025},
isbn = {9798400713941},
publisher = {Association for Computing Machinery},
address = {New York, NY, USA},
url = {https://doi.org/10.1145/3706598.3714057},
doi = {10.1145/3706598.3714057},
booktitle = {Proceedings of the 2025 CHI Conference on Human Factors in Computing Systems},
articleno = {145},
numpages = {31},
location = {
},
series = {CHI '25}
}

@book{Beyer1997,
author = {Beyer, Hugh and Holtzblatt, Karen},
title = {Contextual Design: Defining Customer-Centered Systems},
year = {1997},
isbn = {9780080503042},
publisher = {Morgan Kaufmann Publishers Inc.},
address = {San Francisco, CA, USA}
}

@inproceedings{Zhang2023,
author = {Zhang, Angie and Boltz, Alexander and Lynn, Jonathan and Wang, Chun-Wei and Lee, Min Kyung},
title = {Stakeholder-Centered AI Design: Co-Designing Worker Tools with Gig Workers through Data Probes},
year = {2023},
isbn = {9781450394215},
publisher = {Association for Computing Machinery},
address = {New York, NY, USA},
url = {https://doi.org/10.1145/3544548.3581354},
doi = {10.1145/3544548.3581354},
booktitle = {Proceedings of the 2023 CHI Conference on Human Factors in Computing Systems},
articleno = {859},
numpages = {19},
location = {Hamburg, Germany},
series = {CHI '23}
}

@inproceedings{Zhou2024,
author = {Zhou, Jiayi and Li, Renzhong and Tang, Junxiu and Tang, Tan and Li, Haotian and Cui, Weiwei and Wu, Yingcai},
title = {Understanding Nonlinear Collaboration between Human and AI Agents: A Co-design Framework for Creative Design},
year = {2024},
isbn = {9798400703300},
publisher = {Association for Computing Machinery},
address = {New York, NY, USA},
url = {https://doi.org/10.1145/3613904.3642812},
doi = {10.1145/3613904.3642812},
booktitle = {Proceedings of the 2024 CHI Conference on Human Factors in Computing Systems},
articleno = {170},
numpages = {16},
location = {Honolulu, HI, USA},
series = {CHI '24}
}

@article{Muller1993,
author = {Muller, Michael J. and Kuhn, Sarah},
title = {Participatory design},
year = {1993},
issue_date = {June 1993},
publisher = {Association for Computing Machinery},
address = {New York, NY, USA},
volume = {36},
number = {6},
issn = {0001-0782},
url = {https://doi.org/10.1145/153571.255960},
doi = {10.1145/153571.255960},
journal = {Commun. ACM},
month = jun,
pages = {24–28},
numpages = {5}
}

@article{Sanders2008,
author = {Elizabeth B.-N. Sanders and Pieter Jan Stappers},
title = {Co-creation and the new landscapes of design},
journal = {CoDesign},
volume = {4},
number = {1},
pages = {5--18},
year = {2008},
publisher = {Taylor \& Francis},
doi = {10.1080/15710880701875068},


URL = { 
    
        https://doi.org/10.1080/15710880701875068
    
    

},
eprint = { 
    
        https://doi.org/10.1080/15710880701875068
    
    

}

}

@inproceedings{Stegner2022,
author = {Stegner, Laura and Mutlu, Bilge},
title = {Designing for Caregiving: Integrating Robotic Assistance in Senior Living Communities},
year = {2022},
isbn = {9781450393584},
publisher = {Association for Computing Machinery},
address = {New York, NY, USA},
url = {https://doi.org/10.1145/3532106.3533536},
doi = {10.1145/3532106.3533536},
booktitle = {Proceedings of the 2022 ACM Designing Interactive Systems Conference},
pages = {1934–1947},
numpages = {14},
location = {Virtual Event, Australia},
series = {DIS '22}
}

@misc{Koike2025,
      title={What Drives You to Interact?: The Role of User Motivation for a Robot in the Wild}, 
      author={Amy Koike and Yuki Okafuji and Kenya Hoshimure and Jun Baba},
      year={2025},
      eprint={2501.04929},
      archivePrefix={arXiv},
      primaryClass={cs.HC},
      url={https://arxiv.org/abs/2501.04929}, 
}

@inproceedings{Pelikan2025,
  author = {Pelikan, Hannah R. M. and Mutlu, Bilge and Reeves, Stuart},
  title = {Making Sense of Public Space for Robot Design},
  year = {2025},
  publisher = {IEEE Press},
  booktitle = {Proceedings of the 2025 ACM/IEEE International Conference on Human-Robot Interaction},
  pages = {152--162},
  numpages = {11},
  location = {Melbourne, Australia},
  series = {HRI '25}
}

@inproceedings{Taylor2024,
  author = {Taylor, Angelique and Tanjim, Tauhid and Cao, Huajie and Lee, Hee Rin},
  title = {Towards Collaborative Crash Cart Robots that Support Clinical Teamwork},
  year = {2024},
  isbn = {9798400703225},
  publisher = {Association for Computing Machinery},
  address = {New York, NY, USA},
  url = {https://doi.org/10.1145/3610977.3634967},
  doi = {10.1145/3610977.3634967},
  booktitle = {Proceedings of the 2024 ACM/IEEE International Conference on Human-Robot Interaction},
  pages = {715--724},
  numpages = {10},
  location = {Boulder, CO, USA},
  series = {HRI '24}
}

@inproceedings{Taylor2025,
  author = {Taylor, Angelique and Tanjim, Tauhid and Sack, Michael Joseph and Hirsch, Maia and Cheng, Kexin and Ching, Kevin and St. George, Jonathan and Roumen, Thijs and Jung, Malte F. and Lee, Hee Rin},
  title = {Rapidly Built Medical Crash Cart! Lessons Learned and Impacts on High-Stakes Team Collaboration in the Emergency Room},
  year = {2025},
  publisher = {IEEE Press},
  booktitle = {Proceedings of the 2025 ACM/IEEE International Conference on Human-Robot Interaction},
  pages = {501--510},
  numpages = {10},
  location = {Melbourne, Australia},
  series = {HRI '25}
}

@inproceedings{Hu2024,
  author = {Hu, Junrui and Reyes Cruz, Gisela and Fischer, Joel and Maior, Horia Alexandru},
  title = {Telepresence Robots for Remote Participation in Higher Education},
  year = {2024},
  isbn = {9798400710179},
  publisher = {Association for Computing Machinery},
  address = {New York, NY, USA},
  url = {https://doi.org/10.1145/3663384.3663394},
  doi = {10.1145/3663384.3663394},
  booktitle = {Proceedings of the 3rd Annual Meeting of the Symposium on Human-Computer Interaction for Work},
  articleno = {6},
  numpages = {14},
  location = {Newcastle upon Tyne, United Kingdom},
  series = {CHIWORK '24}
}

@inproceedings{Hsu2023,
  author = {Hsu, Long-Jing and Bays, Janice K. and Tsui, Katherine M. and Sabanovic, Selma},
  title = {Co-designing Social Robots with People Living with Dementia: Fostering Identity, Connectedness, Security, and Autonomy},
  year = {2023},
  isbn = {9781450398930},
  publisher = {Association for Computing Machinery},
  address = {New York, NY, USA},
  url = {https://doi.org/10.1145/3563657.3595987},
  doi = {10.1145/3563657.3595987},
  booktitle = {Proceedings of the 2023 ACM Designing Interactive Systems Conference},
  pages = {2672--2688},
  numpages = {17},
  location = {Pittsburgh, PA, USA},
  series = {DIS '23}
}

@inproceedings{Wang2026LearnMate2,
  author = {Wang, Xinyu Jessica and Lee, Christine P. and Mutlu, Bilge},
  title = {{LearnMate$^2$: Design and Evaluation of an LLM-powered Personalized and Adaptive Support System for Online Learning}},
  booktitle = {Proceedings of the 2026 ACM Designing Interactive Systems Conference},
  series = {DIS '26},
  year = {2026},
  pages = {1907--1924},
  numpages = {18},
  publisher = {Association for Computing Machinery},
  address = {New York, NY, USA},
  location = {Singapore, Singapore},
  doi = {10.1145/3800645.3812972},
  url = {https://doi.org/10.1145/3800645.3812972}
}

@inproceedings{Kim2026,
author = {Kim, Raphael and Chen, Yuning and Ramirez-Figueroa, Carolina and Zhou, Jiwei and Telhan, Orkan and Nicenboim, Iohanna and Dade-Robertson, Martyn and Pevere, Margherita and Robaey, Zo{\"e}},
title = {Biodesign x AI: Interactions in the Algorithmic Wet Lab},
year = {2026},
isbn = {9798400722813},
publisher = {Association for Computing Machinery},
address = {New York, NY, USA},
url = {https://doi.org/10.1145/3772363.3790105},
doi = {10.1145/3772363.3790105},
booktitle = {Proceedings of the Extended Abstracts of the 2026 CHI Conference on Human Factors in Computing Systems},
articleno = {987},
numpages = {6},
location = {
},
series = {CHI EA '26}
}

@inproceedings{Cedric2026,
author = {Faas, Cedric and Kerstan, Sophie and Uth, Richard and Langer, Markus and Feit, Anna Maria},
title = {Design Considerations for Human Oversight of AI: Insights from Co-Design Workshops and Work Design Theory},
year = {2026},
isbn = {9798400719844},
publisher = {Association for Computing Machinery},
address = {New York, NY, USA},
url = {https://doi.org/10.1145/3742413.3789100},
doi = {10.1145/3742413.3789100},
booktitle = {Proceedings of the 31st International Conference on Intelligent User Interfaces},
pages = {804–821},
numpages = {18},
location = {
},
series = {IUI '26}
}

@inproceedings{Klein2026,
author = {Klein, Jacobe and S{\"o}rries, Peter and Mutlugil, Yasemin and George, Ceenu and Altendorf, Maria and M{\"o}ckel, Martin and M{\"u}ller-Birn, Claudia},
title = {With, not For: Co-Designing a Patient-Facing AI Companion Concept for the Emergency Department Waiting Area},
year = {2026},
isbn = {9798400722783},
publisher = {Association for Computing Machinery},
address = {New York, NY, USA},
url = {https://doi.org/10.1145/3772318.3790638},
doi = {10.1145/3772318.3790638},
booktitle = {Proceedings of the 2026 CHI Conference on Human Factors in Computing Systems},
articleno = {579},
numpages = {27},
location = {
},
series = {CHI '26}
}

@article{Lian2013,
  author    = {Lian, Xiaojun and Zhang, Jianhua and Azarin, Samira M. and Zhu, Kexian and Hazeltine, Laurie B. and Bao, Xiaoping and Hsiao, Cheston and Kamp, Timothy J. and Palecek, Sean P.},
  title     = {Directed cardiomyocyte differentiation from human pluripotent stem cells by modulating {Wnt}/$\beta$-catenin signaling under fully defined conditions},
  journal   = {Nature Protocols},
  volume    = {8},
  number    = {1},
  pages     = {162--175},
  year      = {2013},
  month     = jan,
  doi       = {10.1038/nprot.2012.150},
  url       = {https://doi.org/10.1038/nprot.2012.150}
}

@inproceedings{Wagman2025,
author = {Wagman, Kelly B. and Dearing, Matthew T. and Chetty, Marshini},
title = {Generative AI Uses and Risks for Knowledge Workers in a Science Organization},
year = {2025},
isbn = {9798400713941},
publisher = {Association for Computing Machinery},
address = {New York, NY, USA},
url = {https://doi.org/10.1145/3706598.3713827},
doi = {10.1145/3706598.3713827},
booktitle = {Proceedings of the 2025 CHI Conference on Human Factors in Computing Systems},
articleno = {1199},
numpages = {17},
location = {Yokohama, Japan},
series = {CHI '25}
}

@inproceedings{Feng2026,
author = {Feng, K. J. Kevin and Pu, Kevin and Latzke, Matt and August, Tal and Siangliulue, Pao and Bragg, Jonathan and Weld, Daniel S and Zhang, Amy X. and Chang, Joseph Chee},
title = {Cocoa: Co-Planning and Co-Execution with AI Agents},
year = {2026},
isbn = {9798400722783},
publisher = {Association for Computing Machinery},
address = {New York, NY, USA},
url = {https://doi.org/10.1145/3772318.3791673},
doi = {10.1145/3772318.3791673},
booktitle = {Proceedings of the 2026 CHI Conference on Human Factors in Computing Systems},
articleno = {16},
numpages = {23},
location = {Barcelona, Spain},
series = {CHI '26}
}

@inproceedings{Liu2024,
author = {Liu, Yiren and Chen, Si and Cheng, Haocong and Yu, Mengxia and Ran, Xiao and Mo, Andrew and Tang, Yiliu and Huang, Yun},
title = {How AI Processing Delays Foster Creativity: Exploring Research Question Co-Creation with an LLM-based Agent},
year = {2024},
isbn = {9798400703300},
publisher = {Association for Computing Machinery},
address = {New York, NY, USA},
url = {https://doi.org/10.1145/3613904.3642698},
doi = {10.1145/3613904.3642698},
booktitle = {Proceedings of the 2024 CHI Conference on Human Factors in Computing Systems},
articleno = {17},
numpages = {25},
location = {Honolulu, HI, USA},
series = {CHI '24}
}

@inproceedings{OBrien2025,
author = {O'Brien, Gabrielle},
title = {How Scientists Use Large Language Models to Program},
year = {2025},
isbn = {9798400713941},
publisher = {Association for Computing Machinery},
address = {New York, NY, USA},
url = {https://doi.org/10.1145/3706598.3713668},
doi = {10.1145/3706598.3713668},
booktitle = {Proceedings of the 2025 CHI Conference on Human Factors in Computing Systems},
articleno = {876},
numpages = {16},
location = {Yokohama, Japan},
series = {CHI '25}
}

@inproceedings{Wu2022,
author = {Wu, Tongshuang and Terry, Michael and Cai, Carrie Jun},
title = {AI Chains: Transparent and Controllable Human-AI Interaction by Chaining Large Language Model Prompts},
year = {2022},
isbn = {9781450391573},
publisher = {Association for Computing Machinery},
address = {New York, NY, USA},
url = {https://doi.org/10.1145/3491102.3517582},
doi = {10.1145/3491102.3517582},
booktitle = {Proceedings of the 2022 CHI Conference on Human Factors in Computing Systems},
articleno = {385},
numpages = {22},
location = {New Orleans, LA, USA},
series = {CHI '22}
}

@inproceedings{Epperson2025,
author = {Epperson, Will and Bansal, Gagan and Dibia, Victor C and Fourney, Adam and Gerrits, Jack and Zhu, Erkang (Eric) and Amershi, Saleema},
title = {Interactive Debugging and Steering of Multi-Agent AI Systems},
year = {2025},
isbn = {9798400713941},
publisher = {Association for Computing Machinery},
address = {New York, NY, USA},
url = {https://doi.org/10.1145/3706598.3713581},
doi = {10.1145/3706598.3713581},
booktitle = {Proceedings of the 2025 CHI Conference on Human Factors in Computing Systems},
articleno = {156},
numpages = {15},
location = {Yokohama, Japan},
series = {CHI '25}
}

@inproceedings{Pareek2026,
author = {Pareek, Saumya and Govers, Jarod and Kollerup, Naja Kathrine and Wong, Emily and Velloso, Eduardo and Goncalves, Jorge},
title = {Sensemaking in Multi-Agent LLM Interfaces: How Users Interpret Transparency and Trustworthiness Cues},
year = {2026},
isbn = {9798400722783},
publisher = {Association for Computing Machinery},
address = {New York, NY, USA},
url = {https://doi.org/10.1145/3772318.3791157},
doi = {10.1145/3772318.3791157},
booktitle = {Proceedings of the 2026 CHI Conference on Human Factors in Computing Systems},
articleno = {913},
numpages = {20},
location = {Barcelona, Spain},
series = {CHI '26}
}

@inproceedings{Yeh2006,
author = {Yeh, Ron and Liao, Chunyuan and Klemmer, Scott and Guimbreti{\`e}re, Fran{\c c}ois and Lee, Brian and Kakaradov, Boyko and Stamberger, Jeannie and Paepcke, Andreas},
title = {ButterflyNet: a mobile capture and access system for field biology research},
year = {2006},
isbn = {1595933727},
publisher = {Association for Computing Machinery},
address = {New York, NY, USA},
url = {https://doi.org/10.1145/1124772.1124859},
doi = {10.1145/1124772.1124859},
booktitle = {Proceedings of the SIGCHI Conference on Human Factors in Computing Systems},
pages = {571–580},
numpages = {10},
location = {Montr{\'e}al, Qu{\'e}bec, Canada},
series = {CHI '06}
}

@inproceedings{Scholl2015,
author = {Scholl, Philipp M. and Wille, Matthias and Van Laerhoven, Kristof},
title = {Wearables in the wet lab: a laboratory system for capturing and guiding experiments},
year = {2015},
isbn = {9781450335744},
publisher = {Association for Computing Machinery},
address = {New York, NY, USA},
url = {https://doi.org/10.1145/2750858.2807547},
doi = {10.1145/2750858.2807547},
booktitle = {Proceedings of the 2015 ACM International Joint Conference on Pervasive and Ubiquitous Computing},
pages = {589–599},
numpages = {11},
location = {Osaka, Japan},
series = {UbiComp '15}
}

@inproceedings{Zhang2022,
author = {Zhang, Qiaoning and Lee, Matthew L and Carter, Scott},
title = {You Complete Me: Human-AI Teams and Complementary Expertise},
year = {2022},
isbn = {9781450391573},
publisher = {Association for Computing Machinery},
address = {New York, NY, USA},
url = {https://doi.org/10.1145/3491102.3517791},
doi = {10.1145/3491102.3517791},
booktitle = {Proceedings of the 2022 CHI Conference on Human Factors in Computing Systems},
articleno = {114},
numpages = {28},
location = {New Orleans, LA, USA},
series = {CHI '22}
}

@inproceedings{Bo2025,
author = {Bo, Jessica Y and Wan, Sophia and Anderson, Ashton},
title = {To Rely or Not to Rely? Evaluating Interventions for Appropriate Reliance on Large Language Models},
year = {2025},
isbn = {9798400713941},
publisher = {Association for Computing Machinery},
address = {New York, NY, USA},
url = {https://doi.org/10.1145/3706598.3714097},
doi = {10.1145/3706598.3714097},
booktitle = {Proceedings of the 2025 CHI Conference on Human Factors in Computing Systems},
articleno = {905},
numpages = {23},
location = {Yokohama, Japan},
series = {CHI '25}
}

@inproceedings{Ehsan2026,
author = {Ehsan, Upol and Passi, Samir and Saha, Koustuv and McNutt, Todd and Riedl, Mark O and Alcorn, Sara},
title = {From Future of Work to Future of Workers: Addressing Asymptomatic AI Harms to Foster Dignified Human-AI Interaction},
year = {2026},
isbn = {9798400722783},
publisher = {Association for Computing Machinery},
address = {New York, NY, USA},
url = {https://doi.org/10.1145/3772318.3791081},
doi = {10.1145/3772318.3791081},
booktitle = {Proceedings of the 2026 CHI Conference on Human Factors in Computing Systems},
articleno = {595},
numpages = {21},
location = {Barcelona, Spain},
series = {CHI '26}
}

@inproceedings{MartinBoyle2026,
author = {Martin-Boyle, Anna and Leckey, Cara and Brown, Martha and Kaur, Harmanpreet},
title = {PaperTrail: A Claim-Evidence Interface for Grounding Provenance in LLM-based Scholarly Q\&A},
year = {2026},
isbn = {9798400722783},
publisher = {Association for Computing Machinery},
address = {New York, NY, USA},
url = {https://doi.org/10.1145/3772318.3791101},
doi = {10.1145/3772318.3791101},
booktitle = {Proceedings of the 2026 CHI Conference on Human Factors in Computing Systems},
articleno = {621},
numpages = {25},
location = {Barcelona, Spain},
series = {CHI '26}
}

@inproceedings{Chen2026,
author = {Chen, Xinyue and Manjunatha, Varun and Wang, Xu and Siu, Alexa},
title = {From Conversation to Human-AI Common Ground: Extracting Cognitive Workflows for Reuse in Sense-making Tasks},
year = {2026},
isbn = {9798400722783},
publisher = {Association for Computing Machinery},
address = {New York, NY, USA},
url = {https://doi.org/10.1145/3772318.3791669},
doi = {10.1145/3772318.3791669},
booktitle = {Proceedings of the 2026 CHI Conference on Human Factors in Computing Systems},
articleno = {1079},
numpages = {23},
location = {Barcelona, Spain},
series = {CHI '26}
}

@inproceedings{Pu2025AssistanceOrDisruption,
author = {Pu, Kevin and Lazaro, Daniel and Arawjo, Ian and Xia, Haijun and Xiao, Ziang and Grossman, Tovi and Chen, Yan},
title = {Assistance or Disruption? Exploring and Evaluating the Design and Trade-offs of Proactive AI Programming Support},
year = {2025},
isbn = {9798400713941},
publisher = {Association for Computing Machinery},
address = {New York, NY, USA},
url = {https://doi.org/10.1145/3706598.3713357},
doi = {10.1145/3706598.3713357},
booktitle = {Proceedings of the 2025 CHI Conference on Human Factors in Computing Systems},
articleno = {152},
numpages = {21},
location = {Yokohama, Japan},
series = {CHI '25}
}

@inproceedings{Amershi2019,
author = {Amershi, Saleema and Weld, Dan and Vorvoreanu, Mihaela and Fourney, Adam and Nushi, Besmira and Collisson, Penny and Suh, Jina and Iqbal, Shamsi and Bennett, Paul N. and Inkpen, Kori and Teevan, Jaime and Kikin-Gil, Ruth and Horvitz, Eric},
title = {Guidelines for Human-AI Interaction},
year = {2019},
isbn = {9781450359702},
publisher = {Association for Computing Machinery},
address = {New York, NY, USA},
url = {https://doi.org/10.1145/3290605.3300233},
doi = {10.1145/3290605.3300233},
booktitle = {Proceedings of the 2019 CHI Conference on Human Factors in Computing Systems},
pages = {1–13},
numpages = {13},
location = {Glasgow, Scotland Uk},
series = {CHI '19}
}

\end{document}